\documentclass[11pt,a4paper]{article}

\usepackage[utf8]{inputenc}
\usepackage[T1]{fontenc}
\usepackage{lmodern}
\usepackage[margin=2.4cm]{geometry}
\usepackage{amsmath,amssymb,amsthm}
\usepackage{graphicx}
\usepackage{float}
\usepackage{booktabs}
\usepackage{algorithm}
\usepackage{algpseudocode}
\usepackage{xcolor}
\usepackage[colorlinks=true,linkcolor=blue!50!black,citecolor=blue!50!black,urlcolor=blue!50!black]{hyperref}
\newtheorem{theorem}{Theorem}
\newtheorem{proposition}{Proposition}

\newcommand{\figorbox}[2]{%
  \IfFileExists{#1}{\includegraphics[width=#2\linewidth]{#1}}{%
  \fbox{\parbox{#2\linewidth}{\centering\vspace{1.6cm}\textit{[Figure file \texttt{\detokenize{#1}} not found]}\vspace{1.6cm}}}}}

\title{A Blockchain-Enabled Integrity Verification: A Framework for LHashMov Spatiotemporal Indexing}
\author{Natalia Chaudhry\thanks{Corresponding author: \texttt{natalia@pucit.edu.pk}} \and Muhammad Murtaza Yousaf\\
Department of Software Engineering, University of the Punjab, Lahore, Pakistan}
\date{}

\begin{document}
\maketitle

\begin{abstract}
LHashMov is a linear-hash-based spatiotemporal index that achieves amortized $O(1)$ insertion and update for moving-object workloads, but provides no mechanism to detect unauthorized modification of stored coordinates or timestamps. This paper presents the Blockchain Integrity Layer (BIL), a decoupled commitment scheme that adds tamper detection without touching LHashMov's internal structures. We first analyse a SHA-256 design with a hybrid batch-and-time commit policy and lag-tolerant temporal validation (BIL-D), state an explicit threat model, and prove that a valid verdict implies equality with the last committed record. The analysis shows that timestamp-based deferral is the common cause of two weaknesses: false negatives under commit lag, and an evasion in which an adversary who controls only a stored timestamp (or inserts a forged higher-timestamp copy) escapes detection. We therefore introduce BIL-P, a pending-aware verifier with a keyed, hash-chained and externally anchored ledger and an audit pass, whose verdict is exact under any commit policy. On a Brinkhoff-generated workload over the Oldenburg road network, direct coordinate perturbation is detected with no false positives or false negatives under synchronous commitment at tamper rates from 0\% to 50\%. In a twelve-attack matrix ($N=100{,}000$; 285{,}000 honest objects) BIL-D detects none of the timestamp-raising, forged-copy and in-lag attacks, whereas BIL-P detects all of them with no false positives; HMAC closes ledger rewriting and the audit closes rollback and deletion. Against an adaptive adversary that targets queued commitments BIL-D misses a fraction $1-1/B$ of attacks ($66$--$95\%$ for $B\ge3$) and BIL-P misses none. Per record, a single-leaf Merkle update costs $2.2$--$7.1\times$ the BIL commit, and under concurrent writers a sharded BIL ledger reaches $1.74$ million commits/s at eight threads while a globally locked Merkle tree stays near $0.06$ million. The relative cost of verification depends strongly on the index it is attached to: it is $2.3\%$ of range-query latency on our slow prototype, but about $1.4$--$1.6\,\mu$s per record, or $59$--$65\times$ the query time, on an optimised flat-grid index, so the absolute per-record cost, not the percentage, is the portable figure. Scalability beyond the measured range is presented as a projection and not as a measured result.

\end{abstract}

%=====================================================================
\section{Introduction}
Location-aware devices generate continuous streams of moving-object data for fleet tracking, emergency dispatch, and traffic monitoring. Hash-based spatiotemporal indexes such as LHashMov offer high update throughput by replacing hierarchical spatial partitioning with a flat hash table over a normalized spatial grid, but such indexes are entirely transparent to data integrity: once written, a position record can be silently modified with no detection mechanism. An attacker with storage-layer write access could shift a tracked vehicle's position to forge a delivery timestamp; non-adversarial storage errors create equally dangerous silent inconsistencies.

Blockchain technology provides a theoretically grounded foundation for integrity assurance~\cite{r11,r16}. Our key contribution is a lightweight, application-local commitment layer (BIL) that fingerprints each record at write time and re-verifies it at query time, without any network dependency. The ledger is a local append-only commitment store: it is \emph{blockchain-inspired}, and in its hardened form is keyed, hash-chained and externally anchored, but it is not replicated and is not subject to consensus. Section~\ref{sec:threat} states what this does and does not protect against.

We contribute:
(1) a SHA-256 commitment scheme and a hybrid batch-and-time commit policy that amortizes ledger-write cost;
(2) a lag-tolerant verification rule (BIL-D) with a freshness invariant, whose precise statement and proof are given in Section~\ref{sec:security};
(3) a formal account showing that timestamp-based deferral is simultaneously the source of the lag false negatives and of a timestamp-forgery and deduplication-hijack evasion;
(4) BIL-P (Section~\ref{sec:v2}), a pending-aware verifier that is exact under any commit policy, so that the batch size $B$ and time threshold $\Delta$ become a pure throughput and durability decision, together with a keyed, hash-chained, anchored ledger and an audit pass that close the ledger-rewrite, rollback and deletion exposures;
(5) a measured evaluation covering detection accuracy, commit-policy sensitivity, per-operation overhead, query-latency decomposition and query-radius sensitivity on a road-network workload, followed by a twelve-attack matrix, HMAC, hash-chain and Merkle-tree baselines, an optimised index baseline, a second (skewed) workload, and multi-writer throughput (Sections~\ref{sec:evaldetect}--\ref{sec:evalconc}).
The central observation is that in a relocating hash index, stale copies make deduplication part of the soundness argument rather than an optimisation, and that the obvious lag-tolerant check is exploitable; the commitment primitive itself is standard.

The remainder of the paper is organized as follows. Section~\ref{sec:related} situates the work relative to prior spatial index structures and integrity-verification schemes. Section~\ref{sec:bil} describes LHashMov's structure and the BIL's design, threat model and security analysis. Section~\ref{sec:setup} describes the implementation and experimental setup. Section~\ref{sec:eval} presents the experimental evaluation. Section~\ref{sec:lim} discusses limitations, Section~\ref{sec:conc} concludes, and Section~\ref{sec:future} outlines directions for future work.

%=====================================================================
\section{Related Work}\label{sec:related}
Moving object databases must handle continuous, high-frequency position updates while still answering spatial range queries efficiently. Classic spatial and temporal databases were not designed for this. Tree-based moving-object indexes (R-trees~\cite{r4}, R*-trees~\cite{r5}, TPR-style trees~\cite{r6}, multi-version trees~\cite{r17}) offer good range-query performance but incur $O(\log n)$ rebalancing per update, which becomes a bottleneck under thousands of updates per second; grid files~\cite{r7} partition space into fixed pages, trading update efficiency for space imbalance under skewed spatial distributions. Tree-based indices carry the overhead of computationally expensive split/merge operations due to frequent location updates of moving objects. These challenges are discussed and analyzed in detail in~\cite{r2}. Moving-object modeling and trajectory query processing have a long history~\cite{r14,r15}. In contrast, hash-based solutions produce a balanced load with a more uniform distribution of records. One such recent contribution is~\cite{r1}, LHashMov, which combines grid-based spatial decomposition with hash-based update efficiency, building on the idea of linear hashing~\cite{r3}.

\medskip\noindent\textbf{(1) Classical authenticated data structures (ADS).} Merkle hash trees~\cite{r10} and skip-list ADS let an untrusted server prove query-result completeness and soundness to a client. The seminal dynamic-ADS constructions~\cite{r9} target largely static, disk-resident outsourced data and impose $O(\log n)$ per-record maintenance on every insert or update, which is difficult to reconcile with thousands of position updates per second. Streaming-oriented extensions such as CADS~\cite{r8} generalize ADS verification to continuous data streams, but produce only a static-snapshot proof, and that proof is valid only at the instant it is generated, saying nothing about whether a subsequent, legitimate update has since superseded it.

\medskip\noindent\textbf{(2) Blockchain-native ADS for verifiable queries.} A second line embeds ADS-style authentication directly inside a blockchain rather than layering it on a conventional database. vChain~\cite{r20} introduces an accumulator-based ADS that lets a client verify Boolean range-query results returned by an untrusted service provider over blockchain-stored data, and GEM$^2$-tree~\cite{r21} targets the same range-query-verification problem but optimizes specifically for on-chain gas cost in a hybrid on-chain/off-chain storage model. Both achieve strong per-query verifiability but retain $O(\log n)$-scale proof construction and were designed for auditing a possibly dishonest service provider rather than for the update-heavy, single-writer setting of a moving-object index; neither offers dual temporal-freshness validation. A recent contribution in this line,~\cite{r29}, proposes the LGM-tree, which integrates grid-based spatial indexing directly into a Merkle-tree ADS to support authenticated range queries over multi-dimensional data in a collaborative blockchain setting; unlike the BIL, it targets untrusted-server auditing of static on-chain data rather than a continuously updated, single-writer moving-object index, and it does not address commit-lag freshness.

\medskip\noindent\textbf{(3) Permissioned and hybrid blockchain database systems.} Permissioned frameworks such as Hyperledger Fabric~\cite{r12} adapt consensus for enterprise deployments with known validators, and a systematic comparison of hybrid blockchain-database architectures (Veritas, BlockchainDB, BigchainDB)~\cite{r22} shows that even crash-fault-tolerant designs incur materially higher latency than a conventional single-node database due to broadcast and agreement overhead. A single-organization deployment such as ours has no structural need to pay this overhead.

\medskip\noindent\textbf{(4) Blockchain integrity for spatial and spatiotemporal data specifically.} BSMD~\cite{r25} proposes a blockchain-based secure storage mechanism for large-scale spatiotemporal data that pairs on-chain indexing metadata with off-chain raw storage; a follow-on collaborative-storage design~\cite{r26} uses incremental aggregated subvector commitments to bind on-chain and off-chain spatiotemporal data without the linear setup cost of prior vector-commitment schemes. A hierarchical quadrant spatial LSM-tree~\cite{r23} adapts LSM-tree indexing to on-chain geospatial point data, addressing the indexing side of the on-chain spatial-data problem rather than integrity verification of an off-chain index. In the remote-sensing domain, perceptual-hash-based blockchain integrity authentication~\cite{r24} tolerates benign lossy re-encoding while still catching malicious tampering of imagery, and a group-authentication scheme for IoT-sourced spatiotemporal big data~\cite{r27} uses Merkle-tree-based group proofs to authenticate large device populations efficiently rather than to verify individual moving-object records. Privacy of location traces~\cite{r18} is a distinct, orthogonal concern. None of these systems targets a linear-hash moving-object index directly, and none combine per-record commitment with an explicit temporal-validation protocol.

\medskip\noindent\textbf{(5) Lightweight, consensus-free tamper evidence.} A more recent line questions whether full blockchain machinery is needed for tamper-evidence at all: a lightweight Merkle-tree pipeline for IoT edge log integrity~\cite{r28} shows that adaptive-chunking Merkle proofs, entirely decoupled from any consensus protocol, can achieve near-perfect precision/recall tamper detection across a wide range of corruption rates. This philosophy is close to our own decoupled, consensus-free design, though aimed at append-only log integrity rather than an indexed, randomly-updated spatiotemporal store.

\medskip\noindent\textbf{(6) Recent (2026) developments in verifiable and dynamic blockchain data management.} ~\cite{r30} identifies on-chain root-digest maintenance under continuous data insertion as the central obstacle to verifiable queries over dynamic (rather than static, append-only) blockchain data, and proposes a Hybrid-tree ADS whose fixed topology avoids expensive digest recomputation on update; this is the same class of problem the BIL's hybrid batch-and-time commit policy is designed to amortize, though~\cite{r30} targets encrypted keyword search rather than spatial coordinate commitment. Orthogonally,~\cite{r31} reframes on-chain transaction history itself as spatiotemporal-style trajectories, treating temporally ordered account behavior as a first-class analytical object; this is a complementary use of trajectory-style reasoning about a blockchain, rather than a mechanism for verifying data indexed outside of one, and it does not address tamper detection. Neither work targets a moving-object index directly, but together they indicate that both the freshness problem and the trajectory framing remain active research directions.

Rather than embedding authentication inside on-chain storage (vChain, GEM$^2$-tree, LGM-tree), relying on consensus-based replication (Hyperledger Fabric, Veritas/BlockchainDB), or targeting static/streaming data (ADS, CADS, Hybrid-tree) or a different modality (imagery, device-population authentication, on-chain behavioral trajectories), the BIL implements per-record commitment and temporal validation entirely in-process against an existing hash-based spatiotemporal index, eliminating both network dependency and $O(\log n)$ proof overhead. This advantage comes with a weaker adversary model than ADS-based schemes: the BIL does not defend against an untrusted server, and it does not defend against an attacker who controls the whole process (Section~\ref{sec:threat}). Per-record hash commitment, keyed commitments~\cite{r32} and hash-chained, anchored logs~\cite{r33} are established techniques; we do not claim them as contributions. The $O(1)$ versus $O(\log n)$ comparison above is an asymptotic argument for the \emph{per-record} cost of a weaker, single-writer guarantee; Section~\ref{sec:evalcost} measures it against a Merkle-tree baseline rather than asserting it. What the cited schemes do not provide for an update-heavy moving-object index is (i) a verification rule that is exact under batching, with no deferral and hence no lag-induced false negatives; (ii) an analysis showing that the natural lag-tolerant rule is exploitable by an adversary who controls only the stored timestamp; and (iii) the observation that in a relocating hash index, stale copies make deduplication part of the soundness argument. These three points, together with their empirical validation, are the contribution of this paper.

%=====================================================================
\section{LHashMov and the Blockchain Integrity Layer}\label{sec:bil}
LHashMov normalizes raw coordinates into an $m\times m$ grid; each cell maps to a hash bucket via a Grid Identifier (GID), so all objects in the same cell share one GID and are routed to the same bucket. Each bucket uses a two-tier layout: a fixed-capacity primary vector and an overflow vector, while maintaining per-bucket spatial extrema that let a range query skip an entire bucket without scanning its entries, analogous to MBR pruning in R-trees. Insertion hashes the GID under linear hashing, splitting buckets and advancing the split pointer as needed for amortized $O(1)$ growth. Update distinguishes an in-place local update (object stays in its GID) from a non-local relocation (erase-and-reinsert, possibly triggering a split). Range query enumerates intersecting grid cells and deduplicates candidate entries by keeping only the maximum-timestamp copy per object before verification, since stale post-relocation copies would otherwise produce false digest mismatches. This makes deduplication a correctness requirement for the zero-false-positive guarantee, not merely an optimization. A metadata-maintenance step keeps each bucket's spatial extrema current after every insert or split; a naive implementation that updates extrema on every bucket after every insert costs $O(n^2)$ in total, so only the bucket(s) actually affected should be updated, which restores amortized $O(1)$ cost and makes large-$N$ experiments tractable.

\begin{algorithm}[t]
\caption{Insertion with LHashMov}\label{alg:ins}
\begin{algorithmic}[1]
\Require object identifier, timestamp, spatial coordinates
\State Work out the grid cell (GID) from the coordinates.
\State Find the target bucket using linear hashing, taking the current split pointer into account.
\If{the target bucket still has room}
  \State Add the record to the bucket's primary storage.
\Else
  \State Add the record to the bucket's overflow storage.
  \State Split: redistribute the split bucket's entries between itself and a new sibling bucket, using a refined hash function.
  \State Move the split pointer forward.
\EndIf
\State Update spatial metadata, but only for the bucket or buckets that actually changed.
\State Commit the record to the integrity ledger.
\end{algorithmic}
\end{algorithm}

\subsection{Insertion}
Algorithm~\ref{alg:ins} shows the general insertion procedure. A new record is routed to a target bucket using linear hashing. The key property of linear hashing is that only one bucket is ever split at a time, following a set order controlled by a split pointer, so a full table rehash is never needed. If the target bucket is already full, the incoming record goes into overflow storage and a split is triggered. During a split, the bucket's contents are redistributed between itself and a newly created sibling bucket using a refined hash function, and the split pointer moves forward by one. Spatial metadata is then updated, but only for the bucket or buckets whose contents actually changed, not the whole table. This is what keeps insertion cost close to $O(1)$ on average, even though a split itself costs more. Two things stay true after every insertion: each record always sits in the bucket that its GID currently hashes to, and the split pointer moves forward exactly once per split, so no bucket ever gets split twice out of order.

\begin{algorithm}[t]
\caption{Update with LHashMov}\label{alg:upd}
\begin{algorithmic}[1]
\Require object identifier, timestamp, new spatial coordinates
\State Try to find the object's prior record.
\If{a prior record is found and its GID matches the new coordinates}
  \State Local update: change the record in place, no bucket reallocation needed.
  \State Commit the change to the integrity ledger right away.
\ElsIf{a prior record is found but its GID does not match the new coordinates}
  \State Non-local update: remove or invalidate the existing record and run Algorithm~\ref{alg:ins} at the new GID (a split may follow).
  \State Commit the change to the integrity ledger right away.
\Else
  \State No prior record found: run Algorithm~\ref{alg:ins} at the new GID.
  \State Queue the commit instead of writing it immediately, to be flushed later under the batch-and-time commit policy.
\EndIf
\end{algorithmic}
\end{algorithm}

\subsection{Update}
Algorithm~\ref{alg:upd} shows the general update procedure. When a new position arrives for an object, LHashMov first tries to locate that object's prior record. Three outcomes are possible. If a prior record is found and its GID has stayed the same, this is a local update: the record is changed in place, with no bucket reallocation, and the change is committed to the integrity ledger right away. If a prior record is found but its GID has changed because the object crossed into a new grid cell, this is a non-local update, or a relocation: the old record is removed or invalidated and the object is run through the full insertion procedure (Algorithm~\ref{alg:ins}) at the new GID, which may itself trigger a split, and this too is committed right away. If no prior record is found at all, the object is treated as new at this point and is inserted the same way, but its commit is queued rather than written immediately, since there is no earlier committed state for it to build on yet. Queued commits are flushed later under the hybrid batch-and-time commit policy described later in this section, rather than being written one at a time.

\begin{algorithm}[t]
\caption{Range Query with LHashMov}\label{alg:rq}
\begin{algorithmic}[1]
\Require query center and radius
\State \textbf{Cell enumeration:} find the grid cells that overlap the query region.
\State \textbf{Bucket retrieval with pruning:} for each overlapping cell, skip its bucket if the bucket's spatial extremes cannot overlap the query region; otherwise collect its entries as candidates.
\State \textbf{Deduplication:} group candidates by object identifier and keep only the entry with the highest timestamp for each one.
\State \textbf{Verification:} check each deduplicated candidate against the integrity ledger.
\end{algorithmic}
\end{algorithm}

\subsection{Range Query}
Algorithm~\ref{alg:rq} shows how a range query is evaluated, in four stages. First, the grid cells that overlap the query region are found. Second, each overlapping cell's bucket is checked. A bucket is skipped entirely, without being scanned, if its spatial extremes cannot possibly overlap the query region; the remaining buckets contribute candidate entries. Third, since a relocated object can leave behind stale entries visible in its old bucket, the candidate list is deduplicated by object identifier, keeping only the most recent entry (highest timestamp) for each object. Fourth, each deduplicated candidate is checked against the integrity ledger. Deduplication is not just a performance trick here. A stale, pre-relocation entry naturally differs from an object's current committed coordinates, so checking it directly would trigger a false tamper alarm on an object that was never actually tampered with. That makes deduplication a correctness requirement for the framework's zero-false-positive guarantee, not an optional step. (Section~\ref{sec:v2} shows that selecting the surviving copy by its own, attacker-controllable timestamp is itself a weakness, and replaces this selection rule.)

\subsection{Spatial Metadata Maintenance}
Because bucket-level pruning depends on each bucket's spatial extremes being correct, those extremes have to be refreshed after every insertion and every split. Recomputing extremes across the whole bucket table after each operation leads to quadratic overhead as the number of records grows, which quickly becomes impractical. Limiting the refresh to just the bucket or buckets whose contents actually changed (the target bucket on a normal insert, or the split bucket and its new sibling on a split) keeps the extremes accurate while bringing the amortized cost back down to $O(1)$ per operation. This is essential for scaling to large record counts.

\subsection{BIL Design and Correctness}
The BIL is built around three ideas. First, it stays fully decoupled from the index: it only ever talks to LHashMov through a small commit interface, and never reaches into the index's internal state. Second, it is sensitive at the field level, meaning the value it hashes covers the object id, both coordinates, and the timestamp together, written in a fixed decimal format, so that a change in any single one of these four fields produces a different hash. Third, it aims for temporal correctness, which means two things at once: it should never raise a false alarm on data that was never touched, and it should never miss data that actually was.

The commitment itself works by hashing a plain string built from the object id, the $x$ and $y$ coordinates, and the timestamp, always written to a fixed number of decimal places. Fixing the precision matters because two systems can represent the same coordinate slightly differently depending on rounding, and if that were allowed to vary, two honest, untampered readings could hash to different values purely because of formatting rather than any real change. SHA-256~\cite{r13} is used because a tiny change anywhere in the input flips roughly half the output bits, and finding two different inputs that hash to the same output is computationally infeasible. In practical terms, any change that alters the committed string, however small, is caught. Formally, detection is limited by the fixed precision: a change smaller than $10^{-d}$ for $d$ decimal places alters the formatted string only if it crosses a rounding boundary, and is otherwise not detected (Section~\ref{sec:evalattack} measures this probability).

Writing a commit to the ledger on every single update would be costly at high update rates, so commits are grouped instead. A pending commit is flushed once either a set number of updates have piled up or a set amount of wall-clock time has passed, whichever happens first. This puts a hard limit on how far the ledger can ever fall behind the index: it can lag by at most that many updates, or that much time, never more. The time bound presumes that the time trigger is evaluated by a timer or on every operation.

The first verification rule we analyse, BIL-D, checks four things in order, each closing a different failure.

\begin{algorithm}[t]
\caption{Deferral-based object verification (BIL-D)}\label{alg:ver}
\begin{algorithmic}[1]
\Require object identifier, coordinates, timestamp
\State Check that a committed or queued entry exists for this object. If neither exists, verification stops here and the object is reported as tampered; if only a queued, not-yet-flushed first commitment exists, the outcome is \textsc{Deferred}.
\State Check that the committed entry is not older, in logical time, than the record being checked. If it is older due to a pending, not-yet-flushed commit, this is treated as expected lag (outcome \textsc{Deferred}) rather than tampering.
\State Allow a small wall-clock grace window, to account for normal delay in replicated setups.
\State Recompute the commitment hash from the current record and compare it against the committed hash. Equal means valid (\textsc{Valid}), different means tampered (\textsc{Tampered}).
\end{algorithmic}
\end{algorithm}

Taken together, these four steps give a guarantee stronger than any one of them alone: if an object passes verification, then what is currently stored for it is exactly what was last committed. The existence check rules out an attacker inventing an object that was never committed at all. The freshness check rules out comparing against a commit that is not actually the most recent one, while still allowing for the ordinary delay from batching. The grace window only ever relaxes timing; it never touches the coordinate or identity fields. The last step provides the real strength: if the hash comparison passes, then because SHA-256 is collision resistant the stored and committed records must be the same underlying data. Section~\ref{sec:security} makes this claim precise and also states which attacks it does not cover; in particular, it shows that the freshness check is itself an attack surface.

The verification step only ever compares a SHA-256 commitment hash against another commitment hash. It never compares against the ordinary hash LHashMov uses internally to route records into buckets, since that hash exists purely to spread records evenly across storage and carries no security guarantee of any kind.

\subsection{Threat Model and Design Goals}\label{sec:threat}
\textbf{System.} A single trusted writer process updates LHashMov and the BIL ledger; queries run in the same process.

\textbf{Adversary covered by BIL-D.} An adversary who can modify records in the index's storage (primary or overflow vectors) after they were written, but who cannot modify the ledger or the process's memory.

\textbf{Adversaries not covered by BIL-D.} (i) An adversary who can also write the ledger: commitments are plain SHA-256 with no secret, so such an adversary can recompute and overwrite a commitment. (ii) An adversary who forges timestamps so that a modified record falls into the expected-lag branch of Algorithm~\ref{alg:ver} (Section~\ref{sec:security}). (iii) An adversary whose modification is smaller than the quantization resolution of the canonical encoding.

\textbf{Scope of BIL-P.} BIL-P (Section~\ref{sec:v2}) removes (i) for adversaries without the key or the anchor, and (ii) entirely, under the added assumption that the pending queue $P$, the key $K$ and the external anchor reside outside the adversary's reach. Item (iii) remains an inherent consequence of fixed-precision commitment. An adversary who controls the whole process, including $P$ and $K$, defeats every variant.

\textbf{Goals.} (G1) no false alarm on records that were not modified; (G2) detection of modification of any of the four committed fields at verification time, up to quantization and (for BIL-D) commit lag; (G3) constant per-record cost; (G4) no change to LHashMov's internal structures.

\subsection{Security Analysis}\label{sec:security}
This subsection states precisely what the BIL guarantees, proves the guarantees that hold, explains how they relate to the experiments of Section~\ref{sec:eval}, and then examines, attack by attack, what BIL-D does not protect against. We separate the \emph{properties} (what is proved), the \emph{conditions} under which they hold, and the \emph{residual exposures}, because a detection result such as ``100\% accuracy'' is only meaningful relative to an explicit adversary.

\paragraph{Formal setting.}
A record is $r=(\mathit{id},x,y,t)$. Let $Q_d(r)$ denote its canonical quantized form, that is, the four fields written as delimited strings with exactly $d$ decimal places for the numeric fields, and let $c(r)=\mathrm{SHA\text{-}256}(Q_d(r))$ be its commitment. The ledger $L$ maps each object identifier to the pair $(t_c,h_c)$ of the last \emph{flushed} commitment. The pending queue $P$ holds commitments computed at write time that have not yet been flushed. The index holds a stored record $s(\mathit{id})$ for each object. The trusted writer is the only party that creates records and commitments. We call an object \emph{clean} if $Q_d(s(\mathit{id}))$ equals the quantized form of the last record the writer wrote for it, and \emph{modified} otherwise. We assume (A1) SHA-256 is second-preimage resistant, (A2) the delimited fixed-precision encoding is injective on quantized tuples, (A3) neither $L$ nor $P$ can be altered by the adversary, and (A4) the writer's timestamps for a given object are strictly increasing.

BIL-D returns one of three outcomes, following Algorithm~\ref{alg:ver}: (i) if neither $L$ nor $P$ holds an entry for the object, the outcome is \textsc{Tampered} (no commitment exists, so the object was never written by the trusted writer); (ii) if only a queued first commitment exists, the outcome is \textsc{Deferred}; (iii) if the ledger entry is older than the record being checked, that is $t_c<t$, the outcome is \textsc{Deferred} (``expected lag''), and the wall-clock grace window only widens this case; (iv) otherwise the recomputed commitment is compared with $h_c$, giving \textsc{Valid} on equality and \textsc{Tampered} on mismatch. A \textsc{Deferred} result carries no integrity assurance for that object, and in all experiments a tampered object that is deferred is counted as a false negative.

\paragraph{Properties proved.}
We prove four properties of BIL-D: soundness of acceptance, absence of false alarms, detection under synchronous commitment, and a bound on commit lag.

\begin{theorem}[Soundness of \textsc{Valid}]\label{thm:sound}
Under (A1)--(A3), if verification of an object returns \textsc{Valid}, then the object is clean, except with probability negligible in the hash output length.
\end{theorem}
\begin{proof}
\textsc{Valid} is returned only in case (iv) when $c(s(\mathit{id}))=h_c$. Because $h_c=c(r)$ for the writer's last committed record $r$ (A3), equality means $\mathrm{SHA\text{-}256}(Q_d(s))=\mathrm{SHA\text{-}256}(Q_d(r))$. If the object were modified, $Q_d(s)\neq Q_d(r)$, and by (A2) the two hash inputs would differ, so an adversary would have found a second preimage of the committed input. By (A1) this succeeds only with negligible probability; the generic cost of finding one is of the order of $2^{256}$ hash evaluations. The relevant notion is second-preimage (target-collision) resistance rather than the weaker birthday setting, because the committed input is fixed by the writer and not chosen by the adversary.
\end{proof}
The theorem states that an object that passes verification really is what the writer last committed. It says nothing about objects that are \textsc{Deferred}, and it relies on (A3). The paragraphs below examine what happens when (A3) fails.

\begin{proposition}[No false alarms on clean objects]\label{prop:complete}
Under (A2)--(A4), if verification is applied to the \emph{most recent} stored copy of a clean object, the outcome is never \textsc{Tampered}.
\end{proposition}
\begin{proof}
Case (i) cannot occur, because the writer produced a commitment for the object and it is in $L$ or $P$. If it is only queued, the outcome is \textsc{Deferred}. If the ledger holds the latest commitment, then $t_c=t$ by (A4) and the hash comparison succeeds, so the outcome is \textsc{Valid}. If the ledger holds an earlier commitment because the latest one is queued, then $t_c<t$ by (A4) and the outcome is \textsc{Deferred}. In no case is a mismatch compared.
\end{proof}
The restriction to the most recent copy is essential. Suppose a relocation leaves a stale copy $s'$ of the object, with timestamp $t'<t_c$, in its old bucket. If $s'$ were verified directly, then $t'<t_c$ skips case (iii), the hash of $s'$ differs from $h_c$, and the result would be \textsc{Tampered} although nothing was tampered with. Deduplication, which keeps only the highest-timestamp copy before verification, is therefore not an optimization but the mechanism that makes Proposition~\ref{prop:complete} true. This also explains why the zero false-positive result persists at large query radii (Section~\ref{sec:evalradius}), where stale copies are most likely to enter the candidate set.

\begin{proposition}[Detection under synchronous commitment]\label{prop:sync}
Let the batch size be $B=1$ (every commitment is flushed immediately), and let the adversary change the coordinates of a stored record by more than the quantization resolution without changing its timestamp. Then verification returns \textsc{Tampered}, except with negligible probability.
\end{proposition}
\begin{proof}
With $B=1$ the ledger always holds the latest commitment, so $t_c=t$ and case (iii) is not entered. The recomputed hash is taken over a different quantized tuple and therefore differs from $h_c$ except with negligible probability (A1, A2), so the outcome is \textsc{Tampered}.
\end{proof}
Proposition~\ref{prop:sync} is exactly the setting of the detection experiment (Section~\ref{sec:evaldetect}). The 100\% accuracy observed there is not an empirical surprise but a theorem about this tamper model, and the experiment functions as a check that the implementation realizes the theorem (consistent encoding, correct deduplication, correct ledger lookup). The proposition also covers a timestamp that is \emph{lowered}: then $t<t_c$ fails the freshness test in the other direction, case (iii) is skipped, and the hash comparison catches the change. It does not cover a timestamp that is \emph{raised}, which is discussed below.

\begin{proposition}[Lag bound]\label{prop:lag}
Let the size trigger be evaluated whenever a commitment is queued and the time trigger by a timer (or on every operation). Then after any operation completes, at most $B-1$ commitments are queued, and each queued commitment is older than $\Delta$ by at most the flush latency.
\end{proposition}
\begin{proof}
The size trigger flushes as soon as the queue reaches $B$ entries, so the queue never holds more than $B-1$ entries between operations. The timer flushes any entry that reaches age $\Delta$, so no entry stays queued longer than $\Delta$ plus the time taken to flush.
\end{proof}
The bound is what makes the hybrid policy analyzable. If the time trigger were evaluated only when an operation arrives, an idle system could hold queued entries without limit, which is why the proposition states the timer assumption.

\paragraph{Why commit lag produces false negatives, and why the curves flatten.}
Consider an object whose latest commitment is queued. If an adversary modifies its stored record in that interval, BIL-D meets case (ii) or (iii) and returns \textsc{Deferred}. The modification is therefore missed, which is precisely what Section~\ref{sec:evalpolicy} measures. Two features of Proposition~\ref{prop:lag} explain the shape of Fig.~\ref{fig:policy}. First, the exposure window is the shorter of the time to accumulate a batch, roughly $B/\lambda$ for commit arrival rate $\lambda$, and the time threshold $\Delta$; the effective window is therefore approximately $\min(B/\lambda,\Delta)$. While the size trigger binds, increasing $B$ lengthens the window; once $B/\lambda$ exceeds $\Delta$, the time trigger binds and further increases of $B$ change nothing, which is consistent with the flattening of the curves at large $B$. Conversely, a larger $\Delta$ raises the ceiling at which flattening occurs, which is why the four curves are ordered by $\Delta$. Second, the two triggers act through independent mechanisms, so relaxing both enlarges the window more than relaxing either alone, which matches the observed compounding. This account is derived from the design and the measured curves, not from a separate measurement of $\lambda$. It also implies that the false-negative rate is a \emph{conditional} quantity: a tampering event placed at a random time on a random stored object would fall in the window only with probability of the order of the number of queued commitments divided by the number of objects, which is small for large tables, whereas an adversary who targets queued commitments faces no such dilution (Section~\ref{sec:evalpolicyv2}).

\paragraph{Attack-by-attack analysis.}
Table~\ref{tab:attacks} summarizes how BIL-D responds to different adversaries. The first three rows are covered by the properties above; the remainder are exposures.

\begin{table}[H]
\centering
\caption{Outcome of BIL-D against different adversary actions (index-side adversary unless stated).}\label{tab:attacks}
\small
\begin{tabular}{@{}p{2.9cm}p{3.5cm}p{2.5cm}p{6.1cm}@{}}
\toprule
Adversary action & Capability needed & Outcome & Reason\\
\midrule
Change $x$ or $y$ (timestamp unchanged), no commit lag & write to index & Detected & Proposition~\ref{prop:sync}\\
Lower the timestamp, or restore an older legitimate record (rollback) & write to index & Detected & $t<t_c$ skips the lag branch; hash differs from $h_c$\\
Inject an object never written by the writer & write to index & Detected & no entry in $L$ or $P$ (case (i))\\
Change coordinates while the commitment is queued & write to index, correct timing & Missed (\textsc{Deferred}) & ledger entry predates the change; Proposition~\ref{prop:lag}\\
Change coordinates \emph{and} raise the timestamp above $t_c$ & write to index & Missed (\textsc{Deferred}) & enters the expected-lag branch even under $B=1$\\
Insert a forged copy with a higher timestamp than the genuine record & write to index & Missed (\textsc{Deferred}) & wins deduplication, then enters the lag branch; genuine copy is hidden\\
Change by less than $10^{-d}$ & write to index & Detected only with low probability & quantized tuple unchanged unless a rounding boundary is crossed\\
Delete a record & write to index & Not checked & only returned objects are verified\\
Rewrite the commitment, or roll back the ledger & write to ledger & Missed & unkeyed hash can be recomputed (A3 violated)\\
\bottomrule
\end{tabular}
\end{table}

\emph{Timestamp forgery and deduplication hijack.} The freshness test exists to tolerate ordinary batching lag, but it treats ``record newer than the ledger'' as benign. An adversary who raises the timestamp of a modified record above the committed timestamp therefore converts a \textsc{Tampered} outcome into \textsc{Deferred}, and this works even under synchronous commitment, so the zero false-negative property of Proposition~\ref{prop:sync} is specific to unchanged or lowered timestamps. The same lever has a second effect: because deduplication keeps the highest-timestamp copy, an adversary who inserts a forged copy with an inflated timestamp causes it to be selected over the genuine record, which is then never examined. Both exposures follow from using the record's own, attacker-controllable timestamp to decide whether the ledger is ``stale''. The remedy is to make the lag decision depend on trusted state rather than on the record: report \textsc{Deferred} only if the pending queue $P$ actually holds an entry for that object, which is an $O(1)$ lookup, and otherwise compare hashes. Under that rule a forged higher timestamp with no pending entry is compared and flagged. A second remedy for the deduplication hijack is to select the surviving copy using the ledger timestamp $t_c$ rather than the record's own timestamp. BIL-P (Section~\ref{sec:v2}) combines both.

\emph{Ledger tampering and rollback.} Theorem~\ref{thm:sound} depends on (A3). Because the commitment is a plain hash with no secret, an adversary who can write the ledger can recompute the commitment of a modified record and overwrite the old one, and verification will then return \textsc{Valid} for the forged state. Rolling the ledger back to an earlier snapshot together with an earlier index state has the same effect. This is the principal reason BIL-D must not be described as protecting against an attacker who controls the whole storage layer: its protection is only as strong as the separation between where records are stored and where commitments are stored. Two standard mitigations address this. A keyed commitment, $\mathrm{HMAC}_K(Q_d(r))$ with $K$ held outside the storage layer, prevents an adversary without $K$ from forging commitments, though not from deleting or rolling back ledger entries. Hash-chaining ledger blocks, so that each block includes the digest of its predecessor, and periodically anchoring the latest digest outside the system, makes rewriting or rolling back past entries detectable. Both are part of BIL-P and are evaluated in Section~\ref{sec:evalattack}.

\emph{Sub-resolution modification.} Because commitments are computed over $d$ decimal places, an adversary who changes a coordinate by less than $10^{-d}$ leaves the committed string unchanged unless the change crosses a rounding boundary. This is an inherent trade-off of fixed-precision commitment: the precision is fixed precisely so that two honest readings of the same value do not hash differently. Section~\ref{sec:evalattack} shows that such changes are detected with probability close to $\delta\,10^{d}$ for a shift $\delta<10^{-d}$, not with probability zero and not with certainty. The practical consequence is that $d$ should be chosen finer than the smallest movement that matters to the application (for example, coordinates in metres with $d=3$ would resolve one millimetre), and that detection claims should be read as ``up to resolution $10^{-d}$''.

\emph{Omission and coverage.} Verification checks the objects that a query returns. An adversary who deletes a record removes it from the result set, so nothing is checked and nothing is flagged; the BIL provides integrity of returned records, not completeness of results, which is the property ADS-based schemes such as~\cite{r9,r20} are designed to provide. Likewise, an object that is never returned by any query is never verified, so detection latency is unbounded. A background audit that periodically re-verifies the table bounds that latency and detects deletion of previously committed objects (Section~\ref{sec:v2}).

\emph{Index placement.} Because verification operates on the stored record irrespective of where it sits, tampering with entries in overflow vectors rather than primary vectors is treated identically; this is a property of the design and was not tested separately.

\subsection{BIL-P: Pending-Aware, Keyed and Anchored Verification}\label{sec:v2}
The false negatives of Section~\ref{sec:evalpolicy} arise because BIL-D compares the stored record only with the flushed ledger, whereas the commitment of a record is computed at write time and sits in the pending queue $P$ before it is flushed. BIL-P consults $P$ directly, takes the reference timestamp from trusted state, and combines this with a keyed, hash-chained and anchored ledger.

\paragraph{Verification rule.} Let $c^\ast(\mathit{id})$ be the most recent commitment of an object, taken from the pending queue $P$ if it holds an entry and from the ledger $L$ otherwise, with timestamp $t^\ast$ and digest $h^\ast$. Let $S(\mathit{id})$ be the set of stored copies of the object. Verification returns:
\begin{enumerate}
\item \textsc{Tampered} if $c^\ast$ does not exist (never written by the trusted writer);
\item \textsc{Tampered} if some copy in $S$ has $t>t^\ast$ (no commitment covers it);
\item \textsc{Tampered} if no copy in $S$ has $t=t^\ast$ (the genuine copy is missing or rolled back);
\item \textsc{Tampered} if some copy with $t=t^\ast$ has a commitment different from $h^\ast$;
\item \textsc{Valid} otherwise. Copies with $t<t^\ast$ are stale relocation leftovers and are ignored.
\end{enumerate}
There is no \textsc{Deferred} outcome. The relevant timestamp $t^\ast$ comes from trusted state, never from the stored record, which removes the lever used by the timestamp-forgery and deduplication-hijack attacks.

\paragraph{Keyed, chained and anchored ledger.} Commitments are $\mathrm{HMAC}_K(Q_d(r))$~\cite{r32} with $K$ held outside the storage layer. Every flushed commitment $e_i=(\mathit{id},t,h)$ is appended to a log with digest chain $H_i=\mathrm{SHA\text{-}256}(H_{i-1}\,\|\,e_i)$, and the head digest is periodically anchored outside the system, in the manner of tamper-evident logging~\cite{r33}. An audit pass (i) recomputes the chain and compares it with the anchor, (ii) replays the log and compares the result with the ledger map, and (iii) checks that every object in the ledger has a stored copy, which detects deletion of previously committed objects.

\begin{proposition}[Exactness under lag and timestamp forgery]\label{prop:v2}
Assume (A1), (A2), (A4), that $P$, $L$ and $K$ are not accessible to the adversary, and that the adversary may write arbitrary records to the index (any fields, any number of copies). If BIL-P returns \textsc{Valid} for an object, the stored copies with the highest timestamp equal the last record written by the trusted writer, except with negligible probability. If the object is clean, the verdict is never \textsc{Tampered}, for any batch size $B$ and any time threshold $\Delta$.
\end{proposition}
\begin{proof}
\textsc{Valid} requires that no copy lies above $t^\ast$ (rule 2), that at least one copy lies at $t^\ast$ (rule 3), and that every copy at $t^\ast$ hashes to $h^\ast$ (rule 4). By (A1) and (A2) each such copy equals the writer's record, so the copy that deduplication would select is the writer's record. For a clean object the stored copies are the writer's records, whose timestamps are at most $t^\ast$ by (A4), and the copy at $t^\ast$ hashes to $h^\ast$; stale copies are ignored by rule 5. The decision never depends on whether the commitment has been flushed, so commit lag cannot change it.
\end{proof}
The cost is one $O(1)$ lookup in $P$ and $O(B)$ additional memory. The proof depends on $P$ residing in memory the adversary cannot alter; an adversary with that capability defeats every variant. Detection of rollback and rewriting additionally depends on the anchor being held outside the storage domain and being at least as recent as the entries concerned. The audit pass is $O(n)$ in the ledger size and is run periodically, not per query; it is the mechanism that bounds detection latency for objects that no query returns. Because the verdict does not depend on flush state, the commit policy affects only how often the ledger is written, so $B$ and $\Delta$ become a throughput and durability decision rather than a security decision.

\paragraph{Summary of guarantees.}
Table~\ref{tab:guarantees} collects what is claimed for BIL-D, and Table~\ref{tab:guaranteesv2} states how the rows marked ``not provided'' change in BIL-P.

\begin{table}[H]
\centering
\caption{Summary of security properties of BIL-D.}\label{tab:guarantees}
\small
\begin{tabular}{@{}p{3.6cm}p{5.6cm}p{5.7cm}@{}}
\toprule
Property & Holds when & Basis\\
\midrule
\textsc{Valid} implies clean & (A1)--(A3); modification after commit & Theorem~\ref{thm:sound} (proof)\\
Clean implies not \textsc{Tampered} & (A2)--(A4); most recent copy verified & Proposition~\ref{prop:complete} (proof); deduplication is required\\
Coordinate change is detected & $B=1$, timestamp unchanged or lowered, change above resolution & Proposition~\ref{prop:sync} (proof); Fig.~\ref{fig:detect}\\
Lag is bounded & timer-driven time trigger & Proposition~\ref{prop:lag} (proof); Fig.~\ref{fig:policy}\\
Tampering during lag is detected & not provided & measured loss, Fig.~\ref{fig:policy}\\
Protection against ledger-writing adversary & not provided & unkeyed commitment\\
Protection against timestamp forgery & not provided & exposure analyzed above\\
Completeness of query results & not provided & verification covers returned objects only\\
\bottomrule
\end{tabular}
\end{table}

\begin{table}[H]
\centering
\caption{Security properties of BIL-P (changes relative to Table~\ref{tab:guarantees}).}\label{tab:guaranteesv2}
\small
\begin{tabular}{@{}p{3.6cm}p{5.6cm}p{5.7cm}@{}}
\toprule
Property & Holds when & Basis\\
\midrule
Tampering during lag is detected & any $B$, $\Delta$; $P$ not accessible to the adversary & Proposition~\ref{prop:v2}; Section~\ref{sec:evalpolicyv2}\\
Protection against timestamp forgery & same as above & Proposition~\ref{prop:v2}; Section~\ref{sec:evalattack}\\
Protection against ledger rewriting & adversary lacks $K$, or chain anchor is external & HMAC; chain audit; Section~\ref{sec:evalattack}\\
Protection against ledger rollback & anchor external and recent & chain audit; Section~\ref{sec:evalattack}\\
Detection of deleted committed objects & audit pass is run & audit rule (iii); Section~\ref{sec:evalattack}\\
Sub-resolution changes & not provided; probabilistic & fixed-precision encoding\\
Completeness of arbitrary query results & not provided & only returned or previously committed objects are checked\\
\bottomrule
\end{tabular}
\end{table}

%=====================================================================
\section{Implementation and Experimental Setup}\label{sec:setup}
The system is written in C++ and split into three parts that only ever depend on each other in one direction: the driver sets up an experiment and feeds data in, the index handles storage and lookup, and the BIL handles commitment and verification. Because the dependency only runs one way, either the index or the BIL can be swapped out or changed on its own, without touching the other. SHA-256 is implemented to compute a commitment hash.

As in our earlier work on hash-based moving object indices, we restrict our experiments to hash-based structures rather than tree-based ones~\cite{r1}. Tree-based indices are generally built for single-user settings and for querying historical or future positions, while our interest here is current, point-in-time location data under continuous, high-frequency updates. The core evaluation runs on a mobility workload generated with Brinkhoff's network-based moving object generator over the real street network of the city of Oldenburg~\cite{r19}; the trajectories are therefore synthetic, although the network is real. This generator is a common choice for testing spatial data structures under realistic and extreme conditions, since it accounts for factors like speed limits and road capacity, external influences on traffic, rush-hour patterns, and objects changing route as conditions on the network change. The prototype experiments (Sections~\ref{sec:evaldetect}--\ref{sec:evalradius}) were run on a Windows 10, 64-bit system with a Core i7 processor at 3.60 GHz and 8.00 GB of RAM. Table~\ref{tab:params} lists the parameters of these prototype experiments and their tested ranges.

\begin{table}[H]
\centering
\caption{Parameters of the prototype experiments and tested ranges.}\label{tab:params}
\small
\begin{tabular}{@{}p{3.1cm}p{4.2cm}p{6.6cm}@{}}
\toprule
Parameter & Tested Range & Claim Under Test\\
\midrule
Injected tamper rate & 0\% to 50\% of verified objects & Detection accuracy / FPR / FNR independence from attack volume\\
Commit batch size (records) & 1 to 20 & FNR sensitivity to volume-based commit lag\\
Commit time delta & 1,000 ms to 10,000 ms & FNR sensitivity to clock-based commit lag\\
Query radius & 0.5 to 3.0 grid cells & Independence of detection quality from result-set size\\
Dataset scale (projected) & $10^4$ to $10^7$ objects, selectivity held constant & Amortized-cost scaling of insert/update/query\\
Operation type & Insert, local update, range query & Relative visibility of fixed BIL cost against differing baseline costs\\
\bottomrule
\end{tabular}
\end{table}

\subsection{Experimental Harness for the Attack, Cost and Concurrency Experiments}\label{sec:harness}
The experiments of Sections~\ref{sec:evalattack}--\ref{sec:evalconc} are run by a single C++14 harness. It uses SHA-256 and HMAC-SHA-256, a canonical encoding written with fixed six-decimal formatting directly into a stack buffer (rather than through a string stream), raw 32-byte digests compared with byte equality, and a monotonic nanosecond clock. Every timing experiment performs one warm-up pass and then $11$ repetitions, and reports means and medians with 95\% Student-$t$ intervals; every proportion is reported with a 95\% Wilson interval~\cite{r34}. The attack and policy experiments use an index-agnostic record model that exposes the same interface as LHashMov's bucket-fetch routine (an object identifier mapped to the set of stored copies, including stale post-relocation copies), so that the verifier is exercised exactly as in Algorithm~\ref{alg:rq}; the BIL-P verifier was not run inside the integrated LHashMov prototype, which is listed as a limitation (Section~\ref{sec:lim}). The harness was compiled and run in Release mode. The cost, query-overhead and concurrency experiments are single processes run back to back on one machine; the attack and policy experiments use a virtual clock and do not depend on hardware speed.

\begin{table}[H]
\centering
\caption{Parameters of the attack, cost and concurrency experiments.}\label{tab:newparams}
\small
\begin{tabular}{@{}p{3.1cm}p{4.2cm}p{6.6cm}@{}}
\toprule
Parameter & Tested Range & Claim Under Test\\
\midrule
Adversary action & 12 actions (Table~\ref{tab:attackmatrix}) & Which exposures exist, and which are closed by BIL-P\\
Verifier configuration & 5 (deferral rule, prototype rule, BIL-P with SHA, with HMAC, with HMAC and audit) & Contribution of each hardening step\\
Objects $N$ (attack matrix) & $2{,}500$ and $100{,}000$ & Independence from scale; interval width\\
Adversary timing (policy) & random; adaptive (targets queued commitments) & Dependence of lag false negatives on attacker behaviour\\
Baseline structures & BIL (SHA, HMAC, chained), Merkle (single, batch-64) & Measured cost vs.\ $O(\log n)$ ADS\\
Objects $N$ (cost) & $10^3$ to $10^6$ & Scaling measured, not projected\\
Index baseline & naive (sort-based dedup, hash-map ledger); optimised (stamped-array dedup, dense ledger) & Sensitivity of relative overhead to the denominator\\
Workload distribution & uniform; skewed hotspot & Generality beyond one dataset\\
Writer threads & 1, 2, 4, 8 & Single-writer assumption\\
\bottomrule
\end{tabular}
\end{table}

%=====================================================================
\section{Experimental Evaluation}\label{sec:eval}
\subsection{Evaluation Methodology and Parameter Ranges}
The evaluation is organized around independent sweep axes, each chosen to isolate a specific design decision in the BIL rather than to produce a single aggregate performance number. The choice of what to vary, and over what range, follows directly from the claims made in Section~\ref{sec:bil} that needed to be stress-tested rather than merely asserted.

\textbf{Tamper rate.} The injected tamper rate is swept from a no-tampering baseline up through a regime where a substantial fraction of verified objects are corrupted. The lower end establishes the false-positive floor under entirely honest conditions; the upper end deliberately pushes well past what any real deployment would expect, in order to check whether detection quality degrades, saturates, or stays flat as the adversarial burden grows. Sweeping this parameter rather than fixing it at one value is necessary because a detector can trivially look perfect at a single, convenient tamper rate while masking rate-dependent failure modes.

\textbf{Hybrid commit-policy thresholds.} The batch-size trigger and the wall-clock time trigger are swept jointly, from near-synchronous settings to substantially relaxed settings, because the freshness argument predicts that relaxing either threshold widens the window during which the ledger can lag the index. A one-dimensional sweep would not reveal whether the two thresholds interact, so the joint sweep is necessary to check whether their effects are additive, compounding, or largely independent.

\textbf{Query radius.} Radius is swept across a range of grid-cell distances spanning roughly an order of magnitude in candidate-set size. This separates a genuinely geometric effect (result-set growth) from a security-related effect (detection quality), which the design claims should be independent of one another.

\textbf{Dataset scale.} The scalability sweep spans several orders of magnitude in object count, with the spatial grid dimension co-scaled at every point so that query selectivity is held approximately constant. Without this control, a larger dataset would also mean a larger absolute result set per query, conflating a data-volume effect with a result-size effect.

\textbf{Adversary action, verifier configuration, baseline structure, index quality and writer concurrency.} Five further axes (Table~\ref{tab:newparams}) test the exposures identified by the security analysis, compare the cost of the BIL against authenticated-data-structure baselines, test how the relative overhead depends on the speed of the index it is attached to, and relax the single-writer assumption. These experiments report confidence intervals; the prototype experiments of Sections~\ref{sec:evaldetect}--\ref{sec:evalradius} report averaged figures without run-to-run dispersion (Section~\ref{sec:lim}).

Two additional, non-swept evaluations complete the picture. The per-operation overhead comparison (insert, local update, range query) is included because these operations differ by orders of magnitude in baseline cost, so a fixed per-record commitment cost is expected to look very different in relative terms depending on which operation it is attached to. The latency decomposition identifies, stage by stage, which parts of query cost are attributable to the integrity layer versus the underlying index and system effects.

\subsection{Detection Accuracy Under Varying Tamper Rates}\label{sec:evaldetect}
\textbf{Setup and metrics.} The first experiment asks whether detection quality depends on how much of the data is attacked. A set of 2,500 objects is committed under synchronous commitment, a fraction of them (the injected tamper rate, 0\% to 50\% in steps of 5\%) has its coordinates perturbed directly in the index, and every object is then verified. A tampered object flagged as tampered is a true positive (TP), a tampered object not flagged is a false negative (FN), an untampered object verified as valid is a true negative (TN), and an untampered object flagged is a false positive (FP). We report accuracy $=(TP+TN)/2500$, recall $=TP/(TP+FN)$ and false-positive rate $=FP/(FP+TN)$.

\begin{figure}[H]
\centering
\figorbox{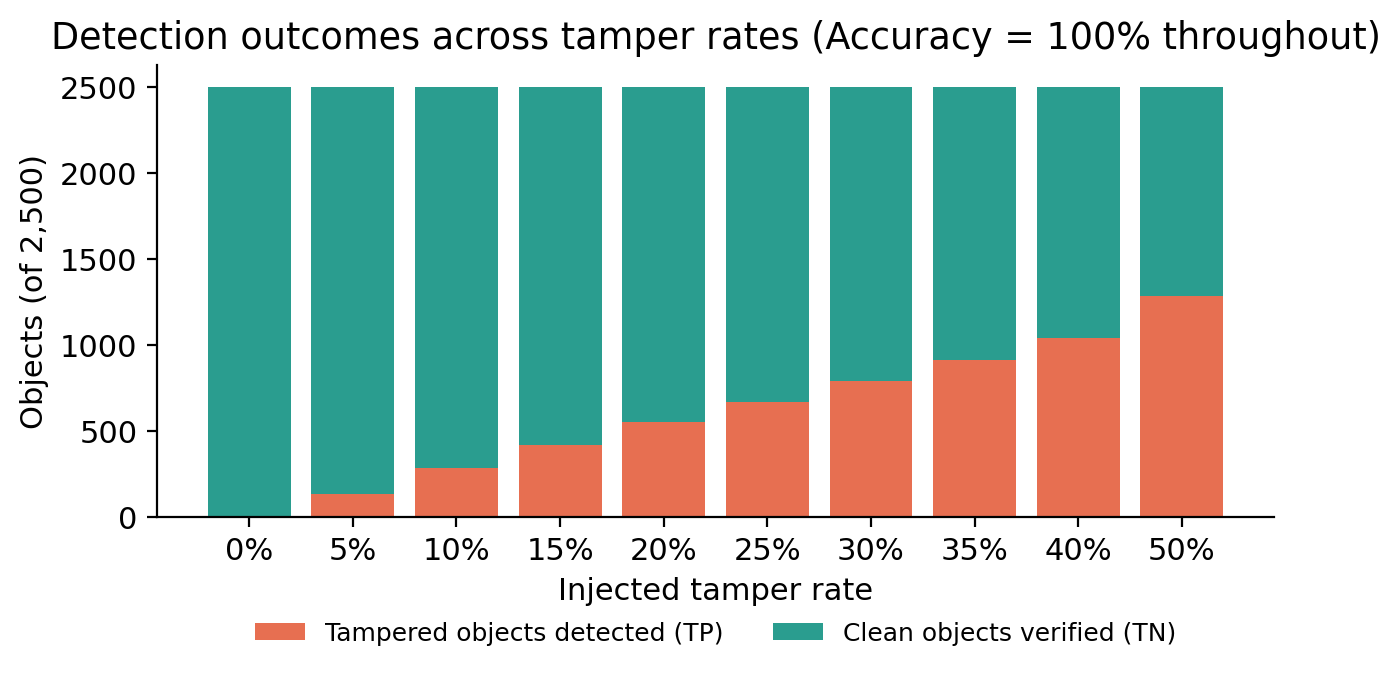}{0.85}
\caption{Detection outcomes (true/false positives and negatives) across the full injected tamper-rate sweep. Detection accuracy remains 100\% throughout, and the count of tampered objects detected tracks the injected rate.}\label{fig:detect}
\end{figure}

\textbf{Observations.} Fig.~\ref{fig:detect} shows detection outcomes across the full tamper-rate sweep. Every object is classified correctly at every tested rate: the tampered subset is entirely captured as true positives, the untampered subset entirely as true negatives, and neither false positives nor false negatives appear at any point, so accuracy and recall are 100\% and the false-positive rate is 0\% throughout. The count of detected tamper events tracks the injected rate essentially linearly: it is zero at a 0\% rate, roughly 125 at 5\% and roughly 1,250 at 50\%, which is the expected $2500\times\text{rate}$. The detector therefore neither saturates, undercounts at high corruption levels, nor overcounts because of an artifact of scale; it reports what was actually altered. The 0\% bar is the false-positive floor: with an entirely honest population, nothing is flagged.

\textbf{Interpretation.} The explanation is mechanistic rather than incidental, and it is the content of Proposition~\ref{prop:sync} and Proposition~\ref{prop:complete}. Tampering here means directly perturbing an object's spatial coordinates before verification, and because SHA-256 has strong avalanche behavior, any change to the hashed input produces a hash that differs from the committed hash with overwhelming probability. There is no plausible path by which a perturbed coordinate reproduces its original commitment hash, so under synchronous commitment the false-negative rate is expected to be identically zero regardless of how many objects are tampered with; the tamper rate only controls \emph{how many} mismatches occur, not \emph{whether} each individual mismatch is caught. Symmetrically, an untampered object's freshly recomputed hash matches its most recent committed hash whenever that commit has already landed, which holds for every object under a synchronous policy, which is why false positives stay at zero even as the tampered population grows. A rate-dependent failure would have indicated an implementation fault, for example inconsistent number formatting between commit and verify time, or stale copies reaching the verifier; its absence is evidence that the encoding, deduplication and ledger lookup are consistent with one another.

The result confirms that the implementation realizes the proved properties at this scale. It does not establish resistance to the exposures analyzed in Section~\ref{sec:security}: the tamper model changes coordinates only, with the timestamp unchanged, and the perturbation magnitude was not varied relative to the encoding resolution. Because the outcome is deterministic under this model, repeated runs would be expected to reproduce it exactly; the limiting concern is the breadth of the adversary, which Section~\ref{sec:evalattack} addresses. What \emph{can} break the guarantee here is not the tamper rate but the freshness of the ledger, which the next experiment probes.

\subsection{Effect of the Hybrid Commit Policy on Detection Quality}\label{sec:evalpolicy}
\textbf{Setup and metrics.} The second experiment varies the two thresholds of the commit policy jointly: batch size $B\in\{1,3,5,10,20\}$ and time threshold $\Delta\in\{1,3,5,10\}$\,s, giving 20 combinations, with BIL-D as verifier. Each combination is run with tampering injected while some commitments are still queued, so that the effect of lag on detection becomes visible. The false-negative rate is FN$/(TP+FN)$ over the tampered objects and the false-positive rate is as before. $B=1$ is synchronous commitment and serves as the reference.

\begin{figure}[H]
\centering
\figorbox{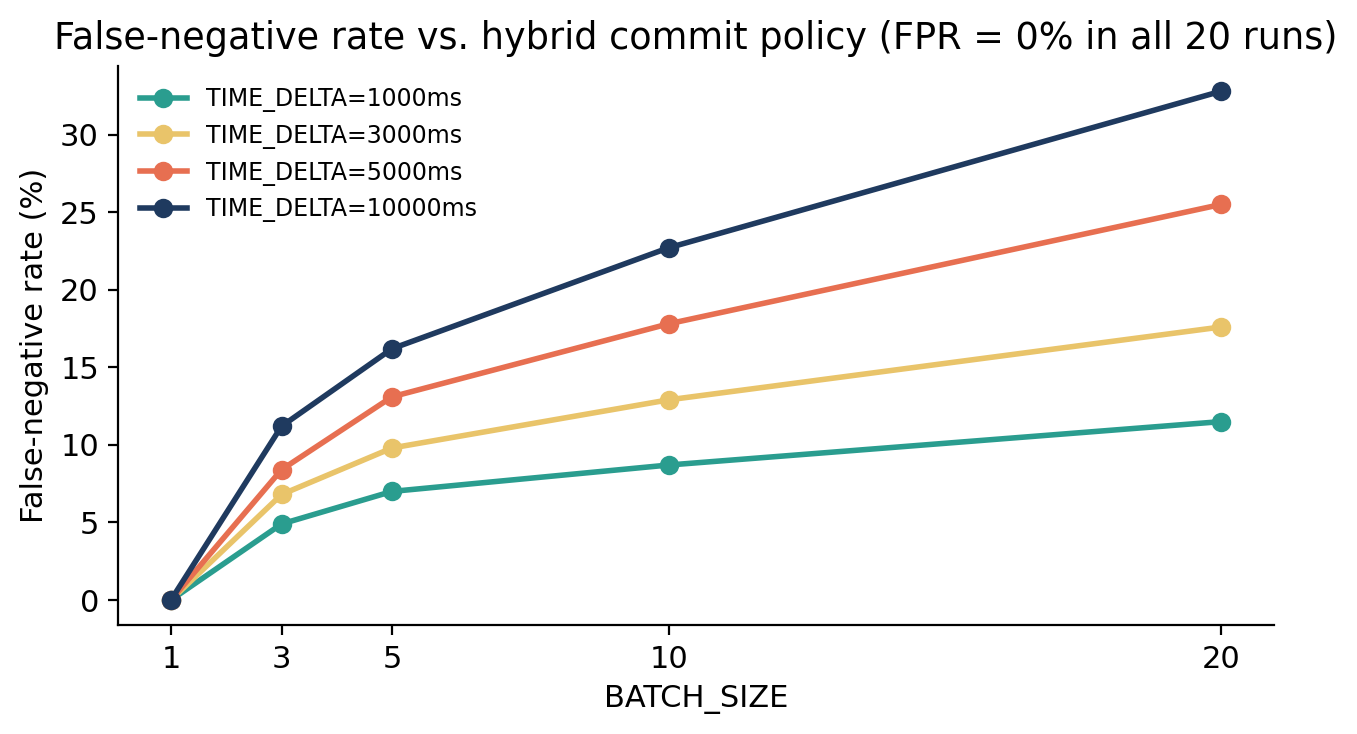}{0.8}
\caption{False-negative rate of BIL-D as a joint function of the commit batch-size and time-delta thresholds, across 20 tested policy combinations. The false-positive rate is 0\% in all 20 runs.}\label{fig:policy}
\end{figure}

\textbf{Observations.} Fig.~\ref{fig:policy} and Table~\ref{tab:policy} give the results. The false-positive rate is zero in all 20 runs. The false-negative rate is zero at $B=1$ for every $\Delta$, as Proposition~\ref{prop:sync} predicts, and increases with $B$ for every $\Delta$ and with $\Delta$ for every $B>1$. At the most relaxed setting tested ($B=20$, $\Delta=10$\,s) roughly one third of tampering events are missed, against roughly 11\% at $B=20$ with $\Delta=1$\,s. The two thresholds compound: moving from ($B=5$, $\Delta=1$\,s), roughly 7\%, to ($B=20$, $\Delta=10$\,s), roughly 33\%, increases the false-negative rate by far more than either change alone (roughly 11\% for $B=20$ alone and roughly 16\% for $\Delta=10$\,s alone). The curves also flatten somewhat at the upper end of the sweep, indicating diminishing marginal sensitivity once the commit lag is already large relative to the rate at which queries arrive. The jump from $B=1$ to $B=3$ is the largest single step on every curve, which shows that most of the exposure is introduced by the first departure from synchronous commitment.

\begin{table}[H]
\centering
\caption{Approximate false-negative rate (\%) of BIL-D by batch size $B$ and time threshold $\Delta$, read from Fig.~\ref{fig:policy}. The false-positive rate is 0\% in every cell.}\label{tab:policy}
\begin{tabular}{@{}lrrrrr@{}}
\toprule
$\Delta$ & $B=1$ & $B=3$ & $B=5$ & $B=10$ & $B=20$\\
\midrule
1\,s & 0 & 4.9 & 7.0 & 8.7 & 11.5\\
3\,s & 0 & 6.8 & 9.8 & 12.9 & 17.6\\
5\,s & 0 & 8.4 & 13.1 & 17.8 & 25.5\\
10\,s & 0 & 11.3 & 16.2 & 22.8 & 32.8\\
\bottomrule
\end{tabular}
\end{table}

\textbf{Interpretation.} This is where the lag-tolerant rule trades something away, for the reason argued in Section~\ref{sec:bil} and proved in Proposition~\ref{prop:lag}. Relaxing either threshold widens the maximum interval during which a write has occurred but has not yet been flushed to the ledger. If a query lands on an object during that interval, and that object has been tampered with in the meantime, verification compares the current record against a commit that predates the tampering; per the freshness check in Algorithm~\ref{alg:ver}, this is indistinguishable from ordinary batching lag, so it is \emph{not} flagged, and the tamper event is missed. The false-positive rate is structurally immune to this relaxation, because the freshness and grace-window checks only ever widen the set of comparisons that are deferred as ``expected lag''; they never cause an object whose commit is up to date to be compared incorrectly (Proposition~\ref{prop:complete}). The batch-size and time-delta effects compound because they widen the lag window through two independent mechanisms (volume-based and clock-based), so worst-case lag is bounded by whichever threshold is reached first, and relaxing both relaxes that bound along both dimensions. The flattening of the curves follows from the effective window $\min(B/\lambda,\Delta)$ derived in Section~\ref{sec:security}: once the time trigger binds, a larger $B$ no longer lengthens the window, and the ordering of the four curves by $\Delta$ reflects the different ceilings at which this happens.

\textbf{Practical reading and its limits.} Under BIL-D the commit policy is not a free performance knob. As a rule of thumb from Table~\ref{tab:policy}, a deployment that cannot tolerate more than roughly 10\% missed events would need to keep $\Delta$ at about 1\,s and $B$ at or below about 10. The magnitude of these rates is, however, conditional on how the injected tampering was timed relative to writes: Section~\ref{sec:evalpolicyv2} shows that the same $(B,\Delta)$ yields anything between $0.002\%$ and $95\%$ depending on the adversary, and that BIL-P removes the dependence altogether.

\subsection{Per-Operation Overhead}\label{sec:evalop}
\textbf{Setup.} The third experiment measures the average time of each of three operations (insertion, local update and range query) on plain LHashMov and on LHashMov with the BIL attached, and reports the difference in absolute and relative terms.

\begin{figure}[H]
\centering
\figorbox{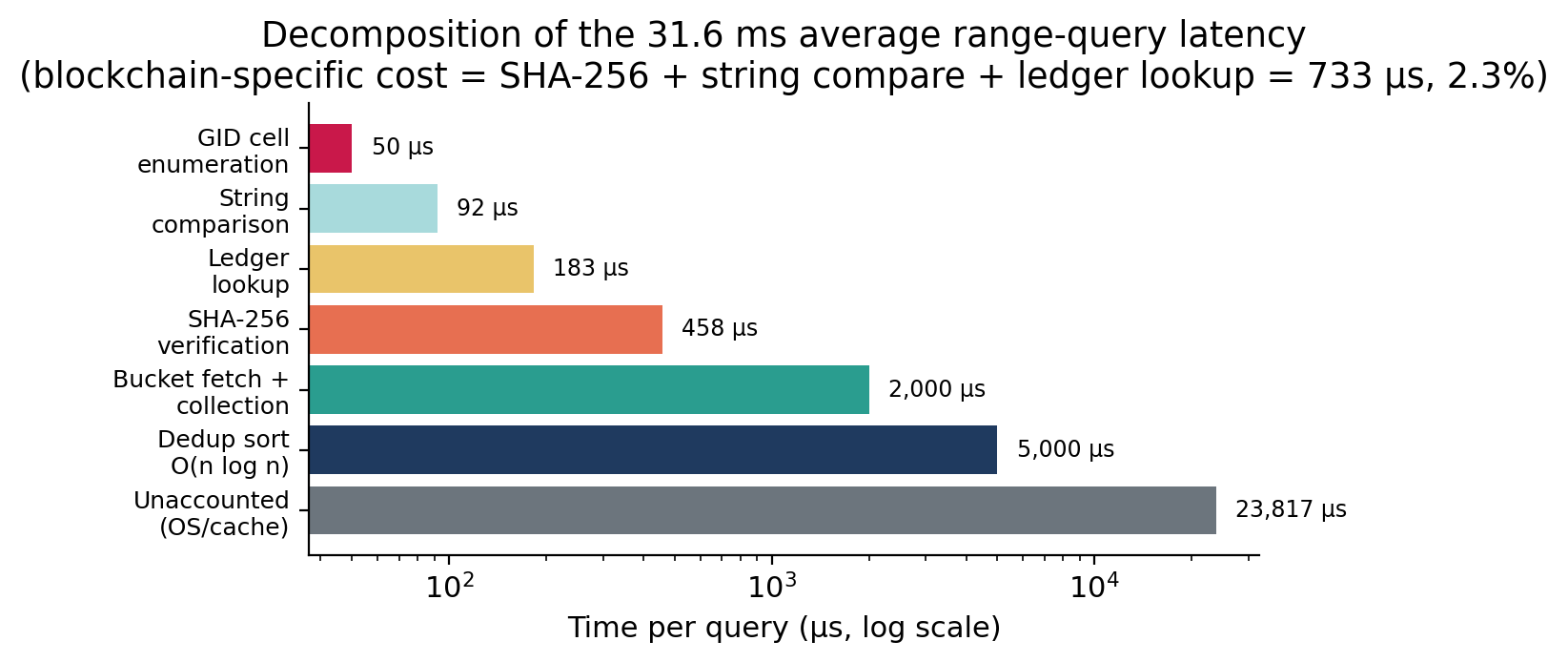}{0.98}
\caption{Absolute and relative per-operation overhead of the BIL against plain LHashMov, for insertion (+9.2\%), local update (+28\%), and range query (+2.3\%). The per-record overhead added is similar across operations; the relative overhead is largest for the cheapest operation.}\label{fig:overhead}
\end{figure}

\textbf{Observations.} Fig.~\ref{fig:overhead} shows relative overheads of $+9.2\%$ for insertion, $+28\%$ for local update and $+2.3\%$ for range query. Converting these to absolute terms with the plotted baselines (roughly 7\,\textmu s for an insertion and 1.8\,\textmu s for a local update), the BIL adds approximately 0.5--0.6\,\textmu s to each insertion or update, that is, to each committed record. For range queries the integrity cost is 733\,\textmu s on a 31.6\,ms query (Section~\ref{sec:evaldecomp}). If that query returned roughly 900 objects, as at radius 2.0 in Fig.~\ref{fig:radius}, this is about 0.8\,\textmu s per verified record, the same order as the per-record cost for insertion and update. The \emph{per-record} cost the BIL adds is therefore broadly similar across all three operations, as expected because the same fixed per-record work (formatting the record into a canonical string, hashing it, and writing or looking it up in the ledger) executes regardless of which operation triggered it. The per-\emph{operation} overhead differs because an insert or update handles one record, whereas a range query verifies every deduplicated candidate. These microsecond figures are estimates derived from millisecond-resolution timers and plotted baselines; per-record costs measured with nanosecond timers are reported in Sections~\ref{sec:evalcost} and~\ref{sec:evalquery}.

\textbf{Interpretation.} What differs sharply is the relative overhead: local update, the cheapest of the three operations by design since it requires no bucket reallocation, shows by far the largest proportional slowdown; insertion, which already pays for hash placement and occasional bucket splitting, shows a smaller proportional slowdown for essentially the same per-record addition; and range query, whose baseline cost is dominated by cell enumeration, bucket scanning, and deduplication over many candidates, shows the smallest proportional slowdown. The explanation is arithmetic rather than specific to the BIL's implementation: adding a roughly constant cost on top of three baselines that differ by orders of magnitude necessarily reads as ``large'' against the cheapest baseline and ``small'' against the most expensive one.

\textbf{Implication for workloads.} A single aggregate overhead percentage is not a meaningful summary, because the relevant number depends on which operation dominates a workload. If a workload contains $N_u$ updates and $N_q$ range queries, the total relative overhead is approximately $(0.5N_u+733N_q)/(1.8N_u+31{,}600N_q)$ in microseconds. With one query per 1,000 updates this is about 3.8\%; with one query per 100,000 updates it rises to about 26\%, approaching the 28\% seen for pure local updates. A high-frequency tracking workload dominated by local updates is therefore considerably more exposed to the BIL's fixed cost than a query-heavy analytical workload, even though both run the identical integrity layer. (These figures are illustrative, computed from the approximate values above.)

\subsection{Range-Query Latency Decomposition}\label{sec:evaldecomp}
\textbf{Setup.} The fourth experiment instruments the range-query path of the prototype and breaks the 31.6\,ms average latency into its constituent stages (cell enumeration, bucket fetch and candidate collection, deduplication, SHA-256 verification, ledger lookup, string (hash) comparison, and an unaccounted residual attributed to OS- and cache-level effects) and aggregates the three BIL-specific stages into a single share of total latency.

\begin{figure}[H]
\centering
\figorbox{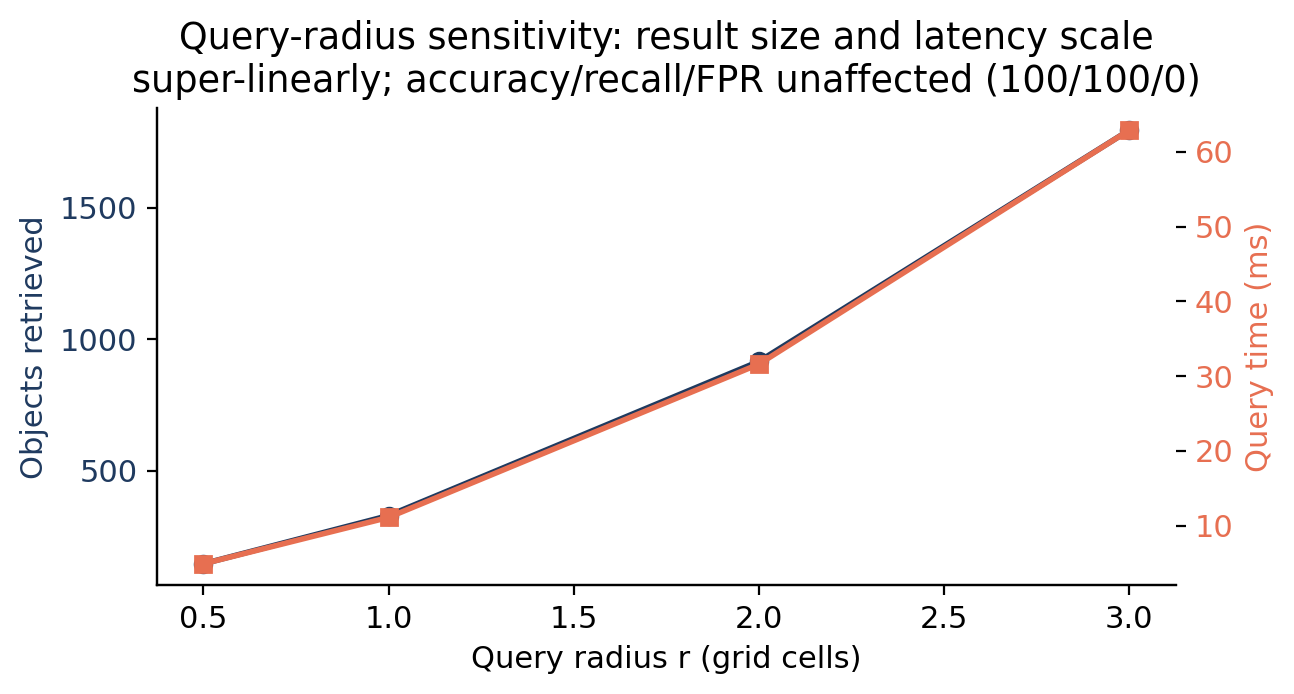}{0.95}
\caption{Stage-by-stage decomposition of the 31.6\,ms average range-query latency of the prototype (log scale). The combined BIL cost (SHA-256 verification, string comparison, and ledger lookup) is 733\,\textmu s, or 2.3\% of total latency; deduplication and the unaccounted OS/cache residual dominate.}\label{fig:decomp}
\end{figure}

\textbf{Observations.} Fig.~\ref{fig:decomp} and Table~\ref{tab:decomp} give the results. The combined BIL-specific share is 733\,\textmu s, or 2.3\% of total query time. Within the integrity layer, SHA-256 verification is the largest component (458\,\textmu s, 1.4\%), followed by ledger lookup (183\,\textmu s, 0.6\%) and hash string comparison (92\,\textmu s, 0.3\%). The two largest individual contributors to total latency are the unaccounted residual (23,817\,\textmu s, 75.4\%) and the deduplication step (5,000\,\textmu s, 15.8\%), both of which belong to the underlying index and query pipeline; together they account for about 91\% of the time. Bucket fetch and collection is a distant third (2,000\,\textmu s, 6.3\%), and cell enumeration barely registers (50\,\textmu s, 0.2\%).

\begin{table}[H]
\centering
\caption{Numerical values behind Fig.~\ref{fig:decomp}, with each stage's share of the 31.6\,ms total.}\label{tab:decomp}
\begin{tabular}{@{}lrrl@{}}
\toprule
Stage & Time (\textmu s) & Share (\%) & Belongs to\\
\midrule
GID cell enumeration & 50 & 0.2 & index\\
Bucket fetch and collection & 2\,000 & 6.3 & index\\
Deduplication sort, $O(n\log n)$ & 5\,000 & 15.8 & index\\
Unaccounted (OS/cache) & 23\,817 & 75.4 & unattributed\\
SHA-256 verification & 458 & 1.4 & BIL\\
Hash string comparison & 92 & 0.3 & BIL\\
Ledger lookup & 183 & 0.6 & BIL\\
\midrule
BIL subtotal & 733 & 2.3 & \\
Total & 31\,600 & 100 & \\
\bottomrule
\end{tabular}
\end{table}

\textbf{Interpretation.} The decomposition locates the non-BIL cost of a range query more precisely than a coarse analytical estimate can. A purely modeled estimate would attribute the residual cost to general index traversal; the measured breakdown instead shows that the dominant costs are the sorting-and-grouping work inherent to deduplication and effects outside any single instrumented stage. Anyone looking to reduce range-query latency in this prototype should therefore target deduplication and general pipeline behavior rather than the integrity layer. The decomposition also shows that deduplication, which Section~\ref{sec:security} identifies as a correctness requirement, is the expensive part of the pipeline, so on this prototype the cost of correctness lies in the index rather than in the cryptography.

\textbf{Why the 2.3\% does not transfer.} Three observations limit how far this figure generalizes. First, about three quarters of the latency is unattributed, and the attribution of that residual to OS and cache effects has not been verified. Second, 31.6\,ms for result sets of the order of a thousand objects, with a 5\,ms deduplication stage, indicates a baseline that is slow relative to an optimised in-memory index. Third, a ratio is sensitive to its denominator: if deduplication were removed entirely, the same 733\,\textmu s would be about 2.8\% of the remaining 26.6\,ms, and if both deduplication and the residual were removed it would be about 26\% of the remaining 2.8\,ms. Section~\ref{sec:evalquery} measures the effect directly against an optimised index and finds that the integrity layer is then the dominant cost. The absolute per-record cost, roughly a microsecond, is the portable quantity.

\subsection{Scalability Projection}\label{sec:evalscale}
\textbf{Setup.} The fifth analysis projects insertion, local-update and range-query time across object counts from $10^4$ to $10^7$, with the grid dimension co-scaled to hold query selectivity approximately constant, so that a larger dataset does not simply mean a larger result set per query.

\begin{figure}[H]
\centering
\figorbox{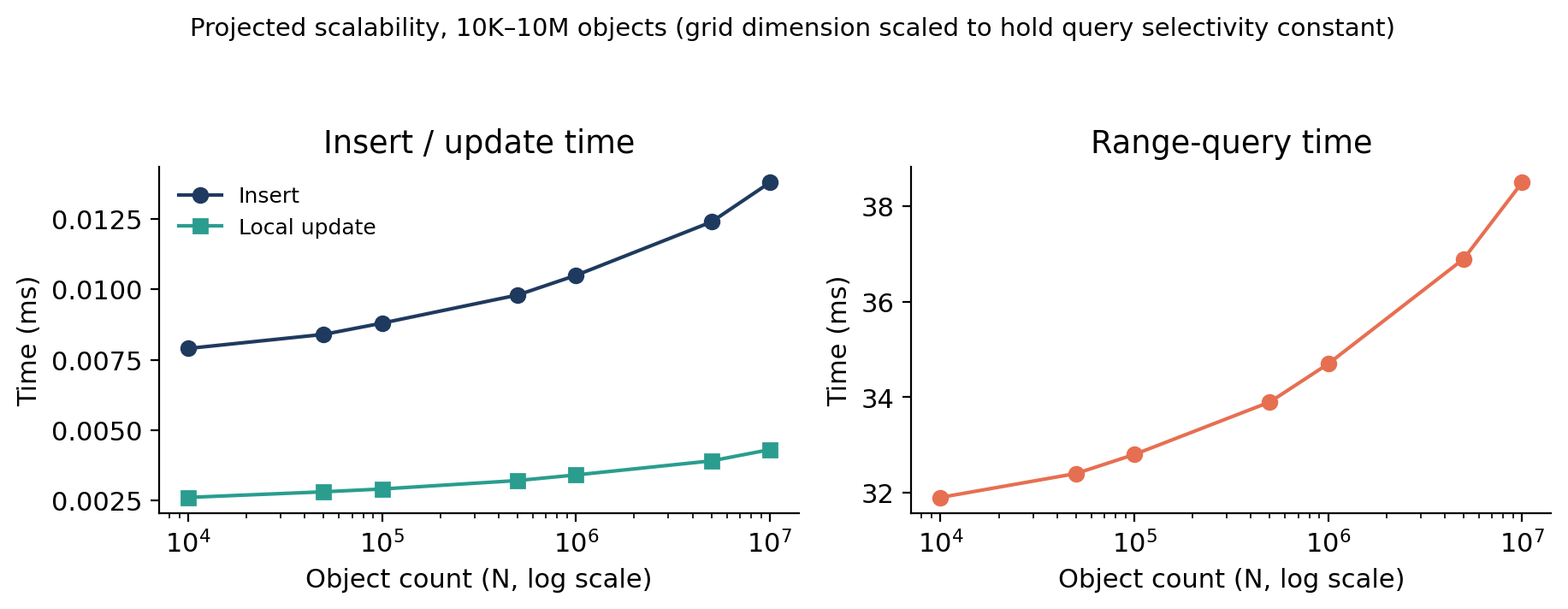}{0.98}
\caption{Projected insertion, local-update, and range-query time across object counts from $10^4$ to $10^7$, with the grid dimension co-scaled to hold query selectivity approximately constant.}\label{fig:scale}
\end{figure}

\textbf{Observations.} Fig.~\ref{fig:scale} shows that insertion and local-update time both grow only modestly, consistent with LHashMov's amortized constant-time insertion behavior and with the bucket-local spatial-metadata maintenance described in Section~\ref{sec:bil}. Local update remains markedly cheaper than insertion throughout, and the gap between the two widens slightly rather than closing as scale increases, because insertion's occasional split cost is more visible at larger table sizes than a purely in-place local update's cost is. Range-query time also grows only modestly once selectivity is held fixed, and its growth curve is shallower and smoother than the growth seen when radius rather than object count is varied, which is what holding selectivity constant should produce: it caps how much any single query's result set can grow purely as a function of how much data has been loaded.

\begin{table}[H]
\centering
\caption{Approximate projected values read from Fig.~\ref{fig:scale} at the two ends of the sweep, and the implied growth per decade of object count.}\label{tab:scale}
\begin{tabular}{@{}lrrrr@{}}
\toprule
Operation & $N=10^4$ & $N=10^7$ & Total factor & Per decade\\
\midrule
Insert (ms) & 0.0079 & 0.0138 & $\times1.75$ & $\times1.20$\\
Local update (ms) & 0.0026 & 0.0043 & $\times1.65$ & $\times1.18$\\
Range query (ms) & 31.9 & 38.5 & $\times1.21$ & $\times1.07$\\
\bottomrule
\end{tabular}
\end{table}

\textbf{Interpretation.} Over three orders of magnitude of object count, insertion and local update grow by roughly 65--75\% in total and range-query time by roughly 20\% (Table~\ref{tab:scale}). Equivalently, per tenfold increase in object count, insertion and update cost rise by about 18--20\% and range-query time by about 7\%; modeled as a power law, this corresponds to exponents of roughly 0.07--0.08 for insertion and update and roughly 0.03 for range queries. This is close to constant but not constant, which is a fair reading of ``amortized $O(1)$'' at these scales: the residual growth is consistent with larger working sets and a rising number of splits, and it is small compared with the three-orders-of-magnitude growth of the data. The BIL does not change this picture, since its per-record cost is independent of table size (Section~\ref{sec:evalcost}).

\textbf{Scope.} This figure is a projection, not a directly measured result at its largest plotted points; it extrapolates the amortized-cost behavior established at measured scales under the stated selectivity-preserving assumption. It is evidence that the amortized-cost guarantees are not expected to break down at larger scale under that assumption, not an empirical claim about behavior at the extreme end of the sweep. Effects that such a projection cannot anticipate, including memory pressure and ledger growth, are discussed in Section~\ref{sec:lim}.

\subsection{Query Radius Sensitivity}\label{sec:evalradius}
\textbf{Setup.} The sixth experiment varies the query radius from 0.5 to 3.0 grid cells at a fixed, moderate tamper rate and records the number of objects retrieved, the query latency, and the detection accuracy, recall and false-positive rate.

\begin{figure}[H]
\centering
\figorbox{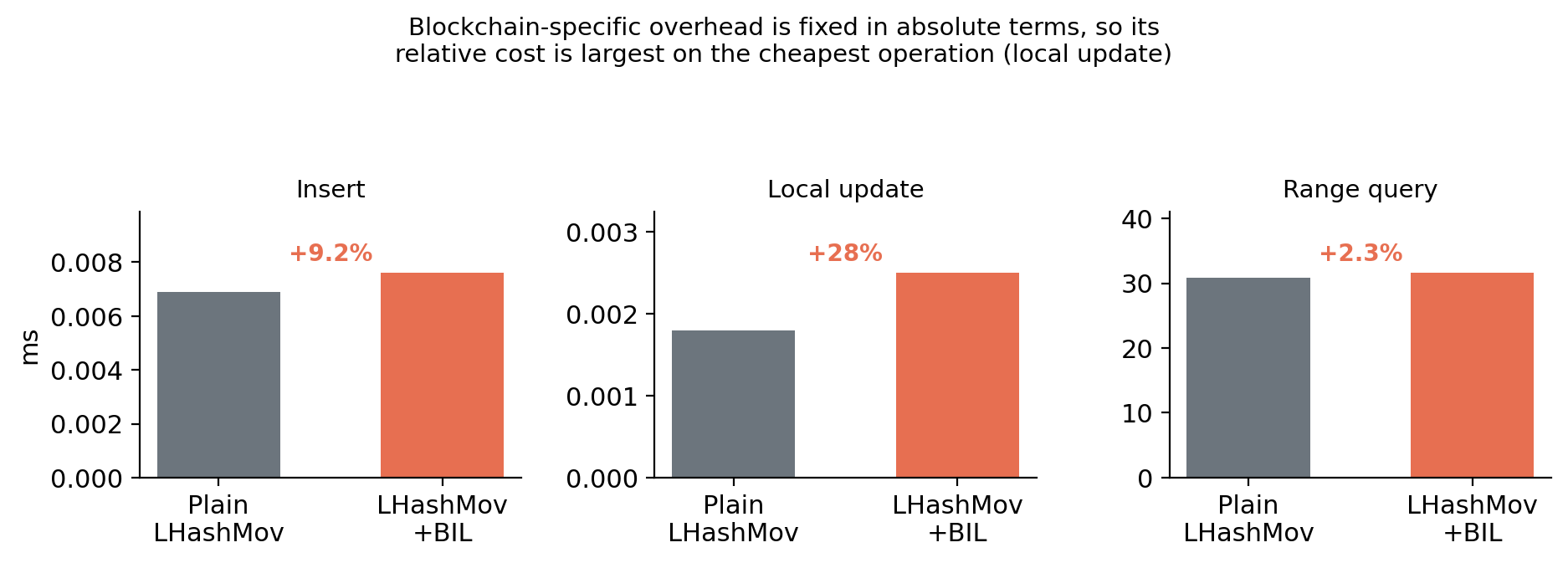}{0.8}
\caption{Objects retrieved and query latency as a function of query radius (0.5 to 3.0 grid cells); both scale super-linearly with radius, while detection accuracy, recall, and false-positive rate remain unaffected (100\%/100\%/0\%) throughout.}\label{fig:radius}
\end{figure}

\textbf{Observations.} Fig.~\ref{fig:radius} shows that both the number of objects retrieved and the query latency grow super-linearly as radius increases. Retrieved objects rise from roughly 150 at radius 0.5 to roughly 330, 920 and 1,800 at radii 1.0, 2.0 and 3.0, and latency rises from roughly 5\,ms to roughly 11, 31 and 63\,ms. This corresponds to a growth exponent between linear and quadratic in the radius (about 1.4 over the full range), which is expected because the number of grid cells intersecting a two-dimensional query region grows roughly with the square of the radius once the region spans several cells, but with a smaller exponent when the region is only a handful of cells across. The two curves track each other closely: latency per retrieved object is roughly constant at about 33--35\,\textmu s across the sweep, so query time is essentially linear in the size of the result set. Dividing the 733\,\textmu s integrity cost by about 900 results (radius 2.0) gives roughly 0.8\,\textmu s per object, about 2.3\% of this per-object time, consistent with the decomposition above. Detection accuracy, recall, and false-positive rate are unaffected by radius across the entire sweep and hold at their ideal values (100\%, 100\% and 0\%).

\textbf{Interpretation.} Query radius is a pure workload-size parameter from the integrity layer's point of view: it changes how many objects must be verified in a given query, but has no bearing on whether any individual verification is correct, since every candidate is still checked independently against its own committed hash. It also reinforces why deduplication is a correctness requirement (Proposition~\ref{prop:complete}): a larger radius creates more opportunities for stale, pre-relocation entries to appear among the candidates, and without deduplication those entries would produce false tamper alarms precisely in the large-radius regime where result sets are largest, which is exactly where the sweep shows a zero false-positive rate. Integrity cost therefore scales linearly with the number of results returned and can be budgeted in the same way as the query itself.

\subsection{Attack-Matrix Evaluation}\label{sec:evalattack}
\textbf{Motivation.} The detection experiment of Section~\ref{sec:evaldetect} uses one tamper type under synchronous commitment, and its 100\% result follows from Proposition~\ref{prop:sync}; it validates the implementation but is weak evidence about attacker behaviour. This experiment provides the evidence on that question.

\textbf{Setup.} Twelve adversary actions (Table~\ref{tab:attackmatrix}) are applied to a random $5\%$ of $N$ objects, with $N=2{,}500$ (30 seeds; 3{,}750 attacked and 71{,}250 honest objects per attack) and $N=100{,}000$ (3 seeds; 15{,}000 attacked and 285{,}000 honest objects per attack). Before the attack every object has been written twice; $30\%$ of relocations leave a stale copy in the index, and $5\%$ of objects have a queued, unflushed commitment, which serves as the honest-lag population for measuring false positives. The chain anchor is taken after population. Five verifier configurations are compared: (a) BIL-D, the rule of Algorithm~\ref{alg:ver} as stated in this paper (\textsc{Deferred} when the ledger timestamp is older than the record's); (b) the \emph{prototype rule}, as implemented in our LHashMov prototype, which tests the opposite direction (record older than ledger); and BIL-P with (c) SHA-256, (d) HMAC, and (e) HMAC plus chain/anchor audit. The existence of two distinct rules is itself a finding: the prototype and the stated algorithm differ, and they coincide on every synchronous case with an unmodified timestamp, which is why the detection experiment of Section~\ref{sec:evaldetect} could not tell them apart. Detection is the fraction of attacked objects flagged by verification, by the audit pass (where enabled), or by a global chain alarm. False positives are flagged objects among all non-attacked objects.

\begin{table}[H]
\centering
\caption{Attack matrix at $N=100{,}000$. Each cell gives the outcome expected from the analysis (D = detected, M = missed, P = probabilistic) followed by the measured detection rate in percent. Columns: (a) BIL-D, (b) prototype rule, (c) BIL-P with SHA-256, (d) BIL-P with HMAC, (e) BIL-P with HMAC and audit. The last row is the false-positive rate over all honest objects of all twelve attacks.}\label{tab:attackmatrix}
\scriptsize
\begin{tabular}{@{}p{4.3cm}ccccc@{}}
\toprule
Adversary action & (a) & (b) & (c) & (d) & (e)\\
\midrule
Coordinate change, $+1.0$ & D / 100 & D / 100 & D / 100 & D / 100 & D / 100 \\
Coordinate change, $+10^{-4}$ & D / 100 & D / 100 & D / 100 & D / 100 & D / 100 \\
Coordinate change, $+10^{-6}$ (resolution) & D / 100 & D / 100 & D / 100 & D / 100 & D / 100 \\
Coordinate change, $+10^{-7}$ (sub-resolution) & P / 10.1 & P / 10.1 & P / 10.1 & P / 10.1 & P / 10.1 \\
Coordinate change and timestamp raised & M / 0 & D / 100 & D / 100 & D / 100 & D / 100 \\
Coordinate change and timestamp lowered & D / 100 & M / 0 & D / 100 & D / 100 & D / 100 \\
Forged copy with higher timestamp & M / 0 & D / 100 & D / 100 & D / 100 & D / 100 \\
Inject object never committed & D / 100 & D / 100 & D / 100 & D / 100 & D / 100 \\
Coordinate change while commitment queued & M / 0 & D / 100 & D / 100 & D / 100 & D / 100 \\
Delete committed record & M / 0 & M / 0 & M / 0 & M / 0 & D / 100 \\
Rewrite ledger entry (no key) & M / 0 & M / 0 & M / 0 & D / 100 & D / 100 \\
Roll back ledger, log and record & M / 0 & M / 0 & M / 0 & M / 0 & D / 100 \\
\midrule
False-positive rate on honest objects (\%) & 0.0 & 4.8 & 0.0 & 0.0 & 0.0 \\
\bottomrule
\end{tabular}
\end{table}

\begin{figure}[H]
\centering
\figorbox{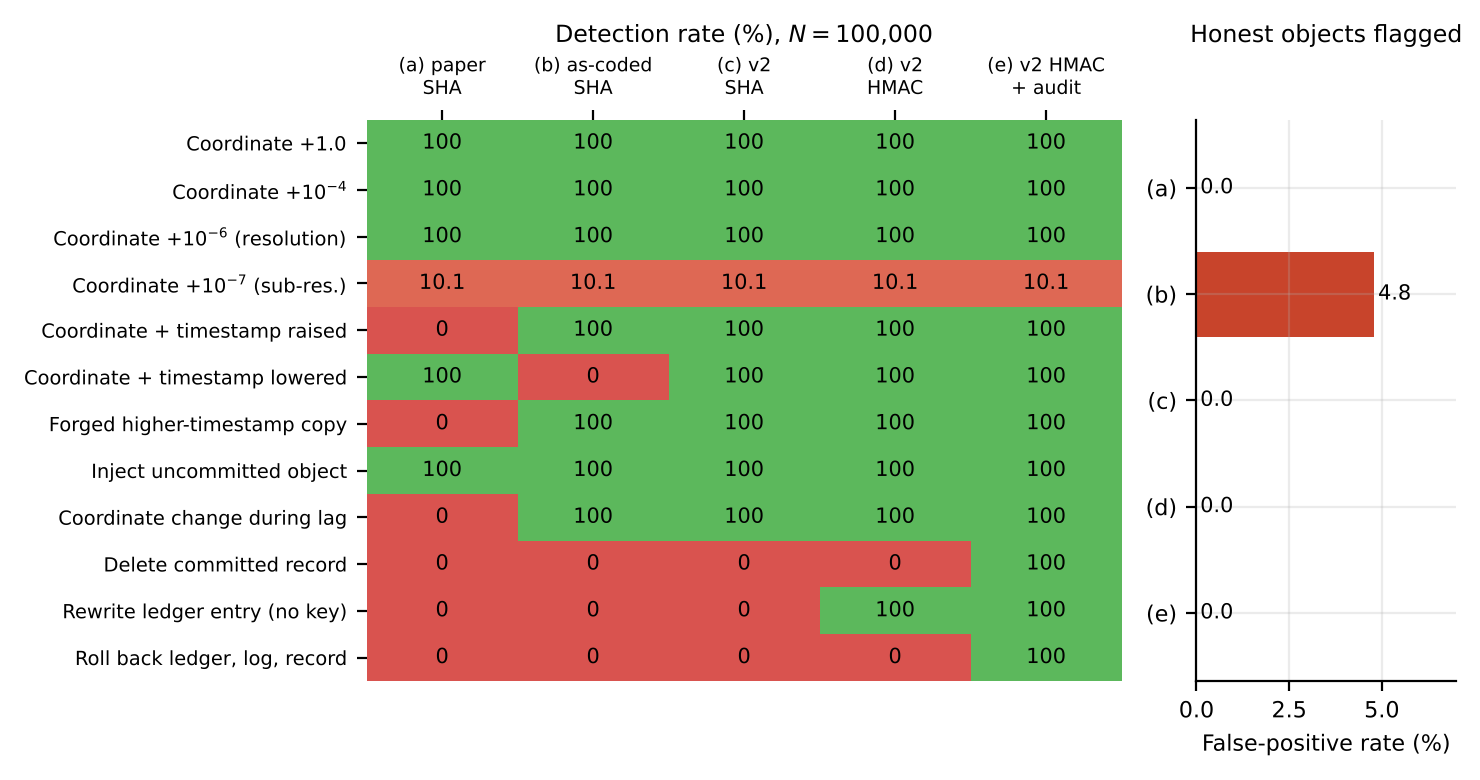}{0.98}
\caption{Measured detection rate for each adversary action and verifier configuration at $N=100{,}000$ (left) and the fraction of honest objects flagged by each configuration (right). Configurations (a)--(e) are as in Table~\ref{tab:attackmatrix}.}\label{fig:attacks}
\end{figure}

\textbf{Results.} All 60 cells of Table~\ref{tab:attackmatrix} (plotted in Fig.~\ref{fig:attacks}) agree with the outcome predicted by the analysis, and the $N=2{,}500$ run (30 seeds) reproduces every cell except the probabilistic row, where the rates are $9.3\%$ and $10.1\%$ respectively (95\% Wilson intervals $[8.4,10.3]$ and $[9.6,10.6]$, which overlap). Five findings follow.

\emph{(i) BIL-D is exploitable through the timestamp.} Configuration (a) detects none of the 15{,}000 attacked objects when the adversary raises the timestamp of a modified record, inserts a forged copy with a higher timestamp, or modifies a record whose commitment is still queued. The first two require only write access to the index and work under synchronous commitment, so they are not an artefact of batching: they are the exposure identified in Section~\ref{sec:security}. The reason is that the rule lets the record's own timestamp decide whether the ledger is stale. Lowering the timestamp, by contrast, is caught, as Proposition~\ref{prop:sync} predicts.

\emph{(ii) The prototype rule fails differently.} Configuration (b) detects the three attacks that (a) misses, but misses the attack that (a) catches (timestamp lowered, $0/15{,}000$), and it flags honest objects: $5.0$--$5.4\%$ of honest objects in every row in which the lag population is honest ($4.8\%$ pooled over all rows in Table~\ref{tab:attackmatrix}, because in the in-lag row those objects are the attacked ones). This is the fraction of objects whose commitment is queued; the rule compares such an object with the older ledger entry and raises a false alarm. It is an operational failure rather than a security gap, but it grows with the lag and would be unusable under batching. The prototype avoided it only because most commits were synchronous.

\emph{(iii) BIL-P closes the timestamp and lag exposures at no false-positive cost.} Configurations (c)--(e) detect all 15{,}000 objects in each of the timestamp-raised, forged-copy and in-lag rows, and flag none of the 285{,}000 honest objects, including the roughly $5\%$ with queued commitments (the 95\% upper bound on the false-positive rate is about $0.001\%$). This is the empirical counterpart of Proposition~\ref{prop:v2}: the verdict is exact because the reference timestamp comes from trusted state.

\emph{(iv) Each hardening step buys exactly one exposure.} An unkeyed ledger is rewritten undetected by (a)--(c) ($0/15{,}000$) and detected by (d) and (e) ($15{,}000/15{,}000$), because the adversary's recomputed SHA-256 commitment does not match the HMAC. Rollback, in which the record, ledger entry and log entry are restored together to an earlier, validly keyed state, is invisible to (a)--(d) and detected only by (e), through the anchored chain. Deletion of a committed record is invisible to every per-query verifier, since a deleted object is never returned, and is detected only by the audit's ledger-to-index check. The keyed ledger alone is therefore not sufficient against a ledger-writing adversary who can also replay old state; the external anchor is what provides that protection.

\emph{(v) Sub-resolution changes are detected with probability close to $\delta\,10^{d}$, not zero.} A shift of $10^{-7}$ with $d=6$ decimals alters the committed string only when it crosses a rounding boundary, which happens for about $10\%$ of values; the measured rate is $10.1\%$ at $N=100{,}000$. The rate is identical for all five configurations, as it must be, since it is a property of the encoding and not of the verifier. An adversary who needs the change to go unnoticed can still succeed with high probability, so $d$ must be chosen finer than the smallest change that matters.

\textbf{Limits.} The proportions pool objects across seeds and treat them as independent; because outcomes are essentially deterministic given the attack and the verifier, the intervals mostly reflect sample size, and the matrix should be read as a test of the verification logic rather than as an estimate of a stochastic rate. The attack model is an index-side and ledger-side adversary acting on one machine; it does not model an adversary who also controls $P$, the key or the anchor, and the audit detects deletion only of objects that were previously committed.

\subsection{Commit-Policy Sweep: BIL-D versus BIL-P}\label{sec:evalpolicyv2}
\textbf{Setup.} The sweep of Section~\ref{sec:evalpolicy} is repeated with two changes. First, two adversaries are used: a \emph{random} adversary that tampers with a uniformly chosen object, and an \emph{adaptive} adversary that targets an object whose commitment is currently queued whenever the queue is non-empty (an adversary with write access to the index can recognise recently written records). Second, BIL-D and BIL-P (SHA-256) are compared on identical event streams with a global queue, a size trigger and a time trigger evaluated at every event, for $B\in\{1,3,5,10,20\}$ and $\Delta\in\{1,3,5,10\}$\,s. Each configuration uses $M=20{,}000$ objects and 5 seeds of 20{,}000 events, half of which are writes and half are an attack followed by a verification, plus an independent verification of an untouched object; this gives $50{,}045$ attack trials and $50{,}045$ honest verifications per configuration. Events arrive on a virtual clock at an average of 200 per second. We report the false-negative rate (FNR) with 95\% Wilson intervals, the false-positive rate, and the number of ledger entries written per 1{,}000 updates.

\begin{figure}[H]
\centering
\figorbox{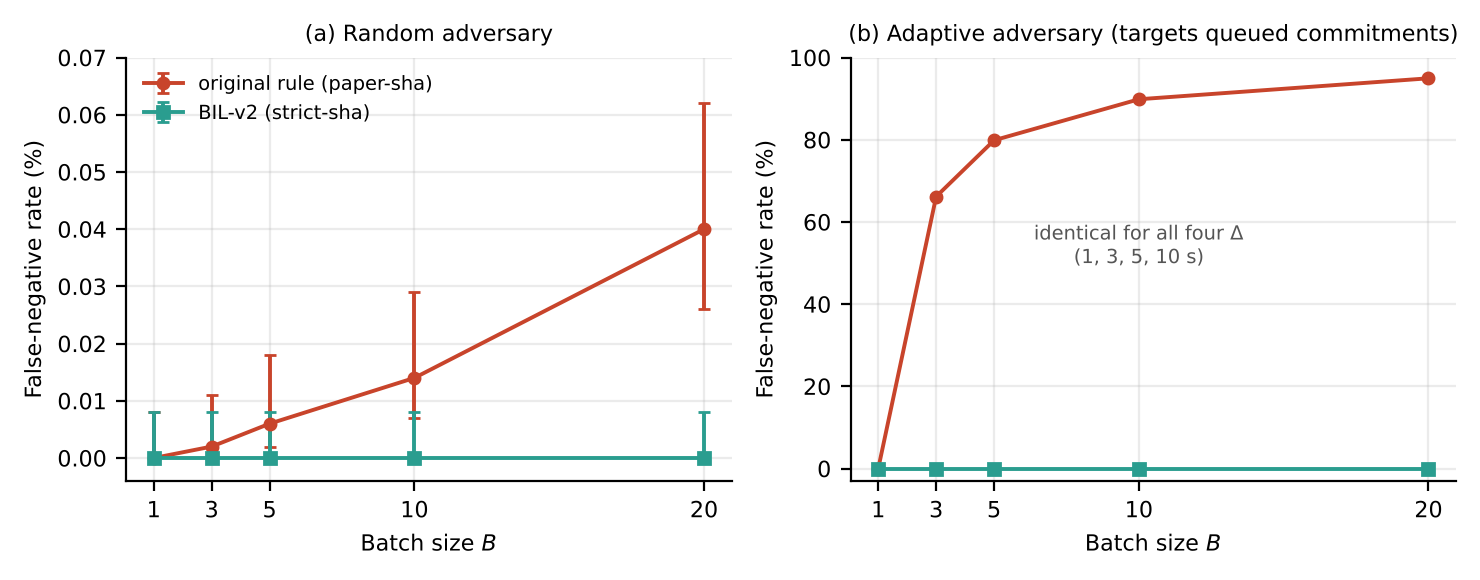}{0.98}
\caption{False-negative rate against batch size for BIL-D and BIL-P, under a random adversary (left) and an adaptive adversary (right). Bars are 95\% Wilson intervals. The curves are identical for $\Delta=1,3,5$ and $10$\,s (see text), so one is shown.}\label{fig:policyv2}
\end{figure}

\begin{table}[H]
\centering
\caption{False-negative rate (\%) of BIL-D by batch size, for both adversaries. BIL-P has $0$ false negatives in all 50{,}045 trials of every one of the 40 configurations (95\% upper bound $0.008\%$). The false-positive rate is $0$ for both rules in every configuration. Values are identical for all four $\Delta$.}\label{tab:policyv2}
\small
\begin{tabular}{@{}lrrrrr@{}}
\toprule
Adversary & $B=1$ & $B=3$ & $B=5$ & $B=10$ & $B=20$\\
\midrule
Random & 0 & 0.002 & 0.006 & 0.014 & 0.040\\
Adaptive & 0 & 66.2 & 79.9 & 89.9 & 95.0\\
\bottomrule
\end{tabular}
\end{table}

\textbf{Results.} Fig.~\ref{fig:policyv2} and Table~\ref{tab:policyv2} give the results. BIL-P produces no false negative in any of the 40 configurations (20 policy settings and two adversaries) and no false positive among the $50{,}045$ honest verifications of any configuration. BIL-D has $\mathrm{FNR}=0$ at $B=1$, as Proposition~\ref{prop:sync} requires, and a rate that depends overwhelmingly on the adversary. A random adversary succeeds rarely, between $0.002\%$ (1 of 50{,}045 at $B=3$) and $0.040\%$ (20 of 50{,}045 at $B=20$), consistent with the fraction of objects whose commitment is queued, roughly the mean queue length over $M$. The adaptive adversary succeeds in $66.2\%$, $79.9\%$, $89.9\%$ and $95.0\%$ of trials for $B=3,5,10,20$ (interval half-widths below $0.5$ percentage points), which is within $0.5$ percentage points of $1-1/B$. The explanation is that with writes and attacks alternating at random the queue holds a uniformly distributed number of entries between $0$ and $B-1$ when an attack arrives, so it is empty only with probability $1/B$; an adversary that waits for a non-empty queue therefore wins almost always once $B$ is moderate.

\textbf{Reading.} Two conclusions follow. First, the lag false-negative rate is not a property of the commit policy alone but of the policy together with attacker timing, and the same $(B,\Delta)$ gives between $0.002\%$ and $95\%$. The $5$--$33\%$ rates of Table~\ref{tab:policy} are one point in this family, set by how the injected tampering was timed relative to writes, and should be read that way. Second, BIL-P removes the dependence entirely: its verdict does not consult whether a commitment has been flushed, so batching cannot create a window.

\textbf{Two limits of this experiment.} (i) The time threshold had no effect: results are identical to every digit for $\Delta=1,3,5$ and $10$\,s. At the simulated rate, about 100 writes per second, a batch of at most 20 commitments fills in at most $0.2$\,s, shorter than the smallest $\Delta$, so the size trigger always binds. This is consistent with the effective window $\min(B/\lambda,\Delta)$ of Section~\ref{sec:security}, but it means that this sweep does not test the $\Delta$ axis and does not reproduce the $\Delta$-dependence of Table~\ref{tab:policy}; a rerun with $\Delta\le200$\,ms or a lower event rate is needed (Section~\ref{sec:future}). (ii) The ledger-write column is uninformative: it ranges from $1000.0$ to $998.4$ entries per 1{,}000 updates, because batching does not reduce the number of ledger \emph{entries}; it reduces the number of flush \emph{operations}, which with the size trigger binding is about $1000/B$ per 1{,}000 updates, and which this harness did not count. The small shortfall at large $B$ is coalescing: an object updated again while its commitment is queued overwrites the queued entry. The in-memory ledger also incurs no durable-storage cost for batching to amortise. The throughput benefit of batching is therefore argued, not measured, in this paper; what the experiment does establish is that BIL-P removes the security cost of batching.

\subsection{Cost Against Authenticated-Data-Structure Baselines}\label{sec:evalcost}
\textbf{Setup.} The $O(1)$ versus $O(\log n)$ comparison of Section~\ref{sec:related} is measured. For $N\in\{10^3,10^4,10^5,10^6\}$ objects, with random access to objects, the harness times per-update and per-verification cost of: the BIL ledger with SHA-256; with HMAC-SHA-256; with SHA-256 plus hash-chain append; a binary Merkle tree updated one leaf at a time; a Merkle tree updated in batches of $64$ with shared ancestors recomputed once; and Merkle proof generation plus client-side verification. A plain hash-map write is included as a reference for the cost of the index write alone. Each point is the mean of $11$ repetitions of $2\times10^5$ operations after a warm-up pass, with a 95\% interval. The interval reflects variation between repetitions within one run, not variation between runs.

\begin{table}[H]
\centering
\caption{Measured cost per operation ($\mu$s, mean $\pm$ 95\% interval over 11 repetitions) by structure and number of objects.}\label{tab:costbaseline}
\scriptsize
\begin{tabular}{@{}lrrrr@{}}
\toprule
Operation & $N=10^3$ & $N=10^4$ & $N=10^5$ & $N=10^6$\\
\midrule
Index write only (reference) & 0.019 $\pm$ 0.004 & 0.131 $\pm$ 0.034 & 0.062 $\pm$ 0.010 & 0.225 $\pm$ 0.037 \\
BIL commit, SHA-256 & 2.43 $\pm$ 0.47 & 7.27 $\pm$ 1.20 & 2.62 $\pm$ 0.07 & 6.17 $\pm$ 0.77 \\
BIL commit, HMAC-SHA-256 & 5.08 $\pm$ 0.42 & 12.68 $\pm$ 0.57 & 5.41 $\pm$ 0.08 & 5.86 $\pm$ 0.17 \\
BIL commit, SHA-256 with chain append & 3.79 $\pm$ 0.34 & 5.67 $\pm$ 1.34 & 3.70 $\pm$ 0.10 & 4.05 $\pm$ 0.33 \\
Merkle update, single leaf & 11.48 $\pm$ 0.29 & 15.76 $\pm$ 0.54 & 18.64 $\pm$ 0.42 & 24.08 $\pm$ 1.02 \\
Merkle update, batch of 64 (per update) & 6.72 $\pm$ 1.15 & 20.94 $\pm$ 2.69 & 12.61 $\pm$ 0.25 & 16.48 $\pm$ 0.49 \\
\midrule
BIL verify, SHA-256 & 2.11 $\pm$ 0.05 & 5.91 $\pm$ 0.55 & 2.58 $\pm$ 0.05 & 1.63 $\pm$ 0.09 \\
BIL verify, HMAC-SHA-256 & 4.93 $\pm$ 0.22 & 5.01 $\pm$ 0.15 & 5.31 $\pm$ 0.09 & 2.84 $\pm$ 0.12 \\
Merkle proof generation and verification & 24.97 $\pm$ 11.60 & 16.53 $\pm$ 0.26 & 20.10 $\pm$ 0.60 & 11.63 $\pm$ 0.04 \\
\bottomrule
\end{tabular}
\end{table}

\begin{figure}[H]
\centering
\figorbox{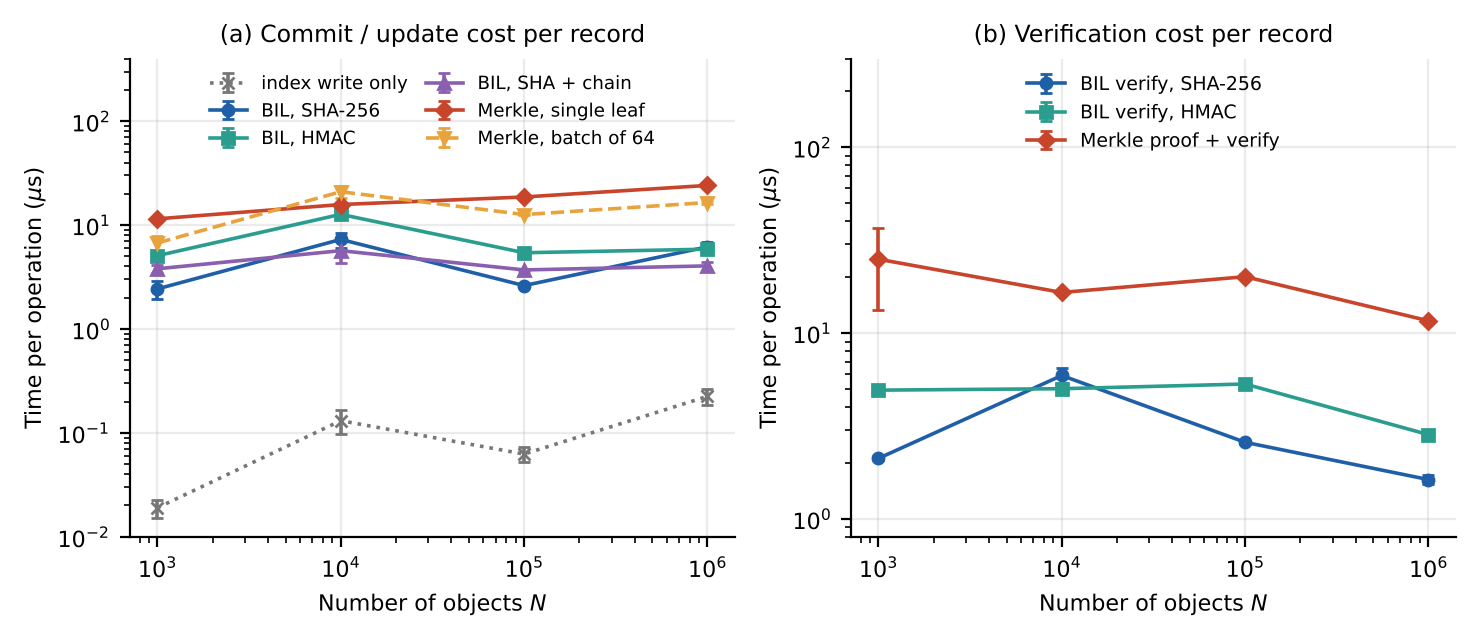}{0.98}
\caption{Cost per record of commitment or update (left) and verification (right) against the number of objects, for the BIL variants and the Merkle baselines (log--log axes; bars are 95\% intervals).}\label{fig:cost}
\end{figure}

\textbf{Results.} Table~\ref{tab:costbaseline} and Fig.~\ref{fig:cost} show the measurements. Three observations are robust. First, the Merkle update cost grows with $N$ while the BIL cost does not: the median single-leaf update rises monotonically from $11.5$ to $15.5$, $18.5$ and $23.7\,\mu$s over three orders of magnitude, about $1.26\,\mu$s per additional tree level (each level costs one 64-byte hash), or roughly $4\,\mu$s per tenfold increase in $N$, whereas the BIL commit shows no growth trend ($2.4$--$7.3\,\mu$s with no monotone pattern). Second, the Merkle structure is more expensive at every $N$ tested, by amounts far outside the intervals: single-leaf update is $2.2$--$7.1\times$ the BIL SHA-256 commit (ratio of medians $5.6$, $2.3$, $7.1$, $3.9$), and proof generation plus verification is $2.8$--$7.6\times$ the BIL verification (ratio of medians $5.9$, $2.8$, $7.6$, $7.1$). Against the keyed BIL, the like-for-like comparison if the tree were also keyed, the single-leaf ratio is smaller, $1.2$--$4.1\times$. Third, keying roughly doubles the BIL commit cost ($2.1\times$, $1.7\times$, $2.1\times$ at $N=10^3,10^4,10^5$), as expected from the four compressions of HMAC against one of plain SHA-256, and the hash chain adds $0$--$1.4\,\mu$s.

Batched Merkle updating is not consistently better than single-leaf updating: it is cheaper at $N=10^3$ and $10^5$ ($6.7$ against $11.5$, and $12.6$ against $18.6\,\mu$s) but dearer at $10^4$ ($20.9$ against $15.8\,\mu$s). With random access, the leaves of a batch of 64 share only the top six or so levels, so the saving is modest, and the per-batch sorting and allocation add overhead; we did not isolate these effects. The batched cost remains $2.7$--$4.8\times$ the BIL commit.

\textbf{Caveats.} Individual BIL cells are noisy across adjacent $N$: the SHA-256 commit is $2.4$, $7.3$, $2.6$ and $6.2\,\mu$s, and the keyed commit is cheaper than the unkeyed one at $N=10^6$ ($5.9$ against $6.2\,\mu$s), which cannot be a real effect. The intervals of Table~\ref{tab:costbaseline} do not capture this between-run variation, which we attribute to system and memory effects but did not investigate, and so no precise scaling exponent is claimed for the BIL; the claim is only that its cost does not grow with $N$ in the range tested. The Merkle proof series at $N=10^3$ has a wide interval ($\pm11.6\,\mu$s) from outliers; its median is $12.7\,\mu$s. Extrapolating the Merkle trend to $10^7$ gives about $28\,\mu$s per update, which is a projection, not a measurement.

\textbf{Absolute level.} The BIL commit in this harness costs $2.4$--$7.3\,\mu$s and verification $1.6$--$5.9\,\mu$s per record, against $0.02$--$0.22\,\mu$s for the index write alone. These are higher than the $0.5$--$0.8\,\mu$s per record estimated from the prototype in Section~\ref{sec:evalop}, because the harness figure includes formatting three floating-point fields into a canonical string, hashing, and a random-access hash-map update, and because it is measured with nanosecond timers rather than inferred from coarse timers and plotted baselines. The measured ratio of $2$--$7\times$ is a smaller gap than the asymptotic argument alone suggests, and it supports the $O(1)$ versus $O(\log n)$ claim in direction, not in orders of magnitude, at $N\le10^6$. The comparison is of cost only: the Merkle structure also provides proofs to an untrusted verifier and completeness of results, which the BIL does not, so the BIL's lower cost is the price of a weaker single-writer, in-process guarantee.

\subsection{Overhead Against Naive and Optimised Index Baselines}\label{sec:evalquery}
\textbf{Setup.} Because a relative overhead depends on the speed of the index it is attached to, the query path is measured on a flat grid-hash index with $N=100{,}000$ objects at a density of about $36$ objects per cell, in two configurations: \emph{naive} (candidate list sorted by identifier for deduplication, ledger in a hash map, as in the prototype) and \emph{optimised} (single-pass deduplication using a stamped array, dense ledger indexed by identifier). Stages are timed with contiguous nanosecond timers (cell enumeration and candidate collection; deduplication; verification), so that no unattributed residual exists by construction. Radii are $0.5$, $1$, $2$ and $3$ cells, with $300$ queries per repetition and $11$ repetitions after warm-up. The experiment is run on a uniform and on a skewed distribution in which positions are drawn as the square of a uniform variate, concentrating objects towards one corner.

\begin{table}[H]
\centering
\caption{Range-query time and verification overhead at radius $2.0$ (mean over 11 repetitions). Overhead is verification time as a percentage of plain query time, with its 95\% interval; the total query time is $1+\text{overhead}/100$ times the plain time.}\label{tab:queryopt}
\scriptsize
\begin{tabular}{@{}llrrrrr@{}}
\toprule
Distribution & Baseline & Objects & Plain query ($\mu$s) & Verification ($\mu$s) & Overhead (\%) & ns/record\\
\midrule
Uniform & naive & 1203 & 53.9 & 1807 & 3\,349 $\pm$ 31 & 1\,502 \\
Uniform & optimised & 1204 & 26.4 & 1642 & 6\,234 $\pm$ 79 & 1\,364 \\
Skewed & naive & 947 & 43.6 & 1454 & 3\,337 $\pm$ 21 & 1\,534 \\
Skewed & optimised & 914 & 19.8 & 1243 & 6\,294 $\pm$ 172 & 1\,360 \\
\bottomrule
\end{tabular}
\end{table}

\begin{figure}[H]
\centering
\figorbox{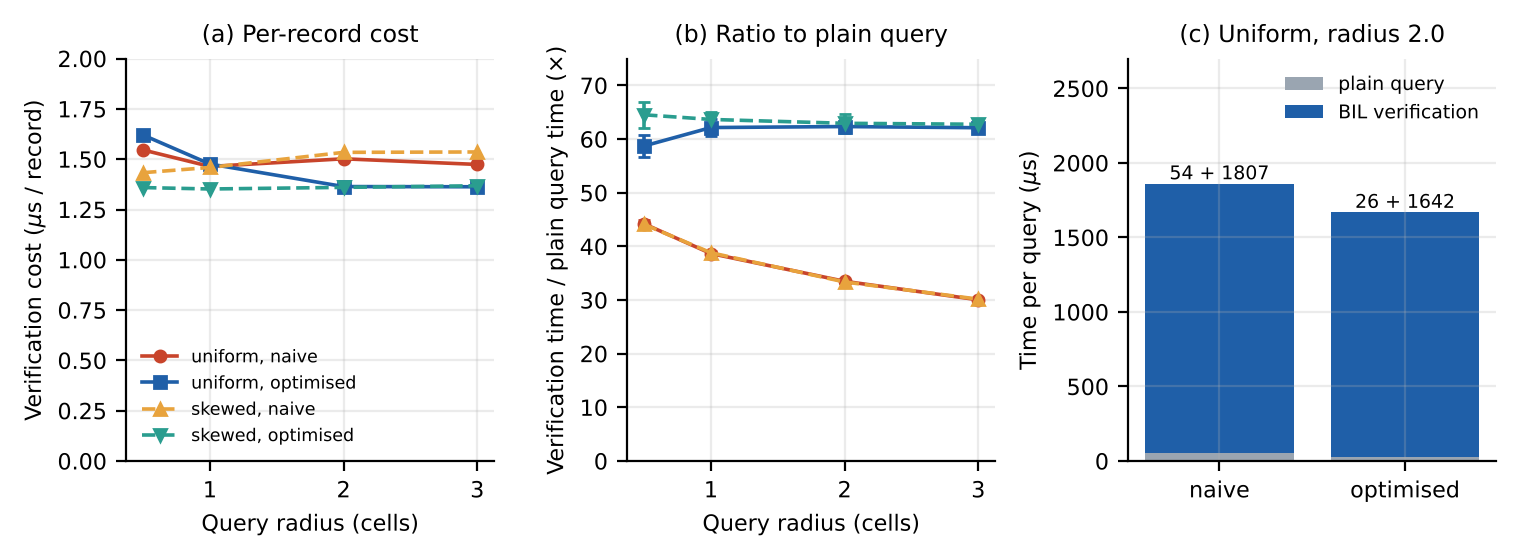}{0.98}
\caption{Verification cost per record (left), verification time relative to plain query time (centre; 95\% intervals), and absolute time split into plain query and verification at radius 2.0 on the uniform workload (right), for the naive and optimised index and for both workload distributions.}\label{fig:query}
\end{figure}

\textbf{Results.} Table~\ref{tab:queryopt} and Fig.~\ref{fig:query} give the results. The per-record verification cost is stable: $1.35$--$1.62\,\mu$s across all radii, both distributions and both index configurations. The plain query is cheap and depends on the baseline: at radius $2.0$ it takes $54\,\mu$s on the naive and $26\,\mu$s on the optimised index (uniform), a $2.0\times$ reduction ($2.2\times$ at radius $3.0$). Verification takes $1.81$ and $1.64$\,ms respectively, so it accounts for $97.1\%$ and $98.4\%$ of the total query time, and is $33.5\times$ and $62.3\times$ the plain query. Over all radii, verification takes $30$--$44\times$ the plain query on the naive index and $59$--$65\times$ on the optimised one, so a verified query takes roughly $31$--$46\times$ and $60$--$66\times$ as long as an unverified one. The skewed workload gives the same picture (per-record cost $1.35$--$1.54\,\mu$s; overhead $30$--$44\times$ and $63$--$65\times$), so within these two distributions the result does not depend on uniformity. On the naive index the overhead ratio falls with radius ($44\times$ to $30\times$) because deduplication by sorting grows faster than linearly in the candidate count while verification grows linearly; on the optimised index both are linear and the ratio is flat. The dense ledger saves only $9$--$15\%$ of verification time ($1.81$ to $1.64$\,ms on the uniform workload, radius $2.0$), so the ledger lookup is not the bottleneck; encoding and hashing are.

\textbf{Consequence for the overhead figure.} The 2.3\% figure of Section~\ref{sec:evaldecomp} is a ratio against a prototype whose range query takes $31.6$\,ms for roughly 900 objects, about $35\,\mu$s per object, which is on the order of a thousand times the cost per object of the flat grid ($0.02$--$0.05\,\mu$s per object, plain). Against an index of that speed, verifying every returned record is the dominant cost of the query, not a minor addition. The statement that the integrity layer is a minor contributor to range-query time is therefore a property of the slow prototype, not of the design; the portable quantity is the absolute per-record cost of about $1.4$--$1.6\,\mu$s, and its consequence for any fast index is that per-query verification of the whole result set is expensive.

\textbf{Caveats and options.} The flat grid does no per-object spatial filtering, so its plain cost is a lower bound for an index that tests each candidate against the query region; a real index would have a larger denominator and a smaller ratio, though not by the factor separating it from the prototype. The per-record cost depends on the canonical encoding (three floating-point conversions) and the hash implementation, neither of which was optimised; a binary encoding and hardware-accelerated SHA-256 would lower it, by an amount we did not measure. Because a commitment is immutable until the next write, a verification verdict could be cached per object and invalidated on update, or verification could be run on a sample or off the query path; these options reduce the cost but also change the guarantee (a sampled or cached verdict is weaker than checking each record at query time), and none is evaluated here.

\subsection{Multi-Writer Throughput}\label{sec:evalconc}
\textbf{Setup.} The single-writer assumption is relaxed to concurrent writers on one machine. With $1$, $2$, $4$ and $8$ threads, each performing $200{,}000$ commit operations on random objects among $N=100{,}000$, two designs are compared: the BIL ledger split into $64$ independently locked shards, with hashing performed outside the lock; and a single Merkle tree whose root forces one global lock around the path update. Each point is a single run; no interval is available.

\begin{table}[H]
\centering
\caption{Commit throughput (million operations per second) by number of writer threads (single run per point).}\label{tab:conc}
\small
\begin{tabular}{@{}lrrrr@{}}
\toprule
Design & 1 thread & 2 threads & 4 threads & 8 threads\\
\midrule
BIL, 64 shards & 0.622 & 0.963 & 1.150 & 1.738\\
Merkle, global lock & 0.088 & 0.064 & 0.055 & 0.060\\
\bottomrule
\end{tabular}
\end{table}

\begin{figure}[H]
\centering
\figorbox{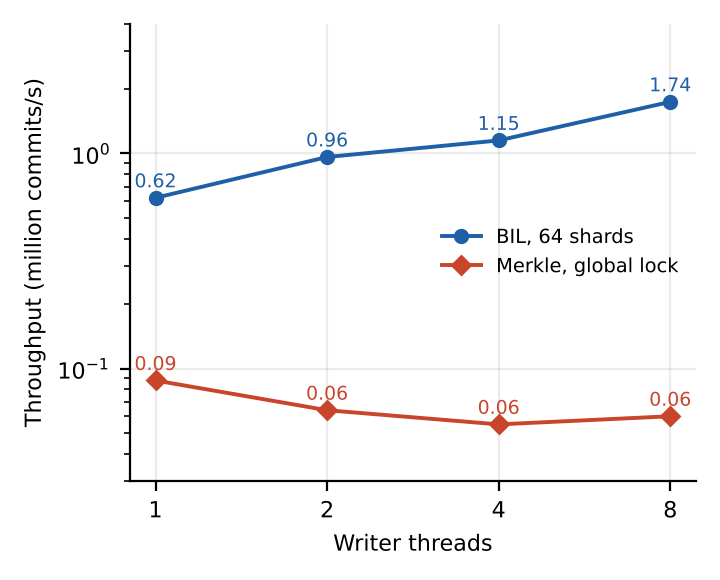}{0.55}
\caption{Commit throughput against the number of writer threads for the sharded BIL ledger and a globally locked Merkle tree (log scale).}\label{fig:conc}
\end{figure}

\textbf{Results.} Table~\ref{tab:conc} and Fig.~\ref{fig:conc} show the commit throughput. The sharded BIL ledger scales from $0.62$ to $1.74$ million commits per second, a speedup of $1.55\times$, $1.85\times$ and $2.79\times$ at two, four and eight threads (parallel efficiency $77\%$, $46\%$ and $35\%$). The globally locked Merkle tree does not scale at all: its throughput falls from $0.088$ to $0.064$ and $0.055$ million per second at two and four threads and is $0.060$ at eight, since every update serialises on the root and lock hand-off adds overhead. The ratio of the two designs grows from $7.1\times$ at one thread to $29\times$ at eight. The sub-linear scaling of the BIL is expected to reflect a combination of the number of physical cores, memory allocation inside the shard maps and contention on the shard locks; we did not separate these. The structural reason for the difference is that BIL commitments are independent per object, so they partition across shards, whereas every Merkle update must modify the shared root.

\textbf{Caveats.} The test measures the commitment layer only, not a concurrent LHashMov, whose bucket splits would need their own synchronisation; it keeps no pending queue or chain, which would add shared state; and it does not test clock skew across machines, so the wall-clock grace window remains untested in a distributed setting (Section~\ref{sec:lim}). A Merkle tree can be partitioned into independent sub-trees to reduce contention, at the cost of several roots; that variant was not tested.

\subsection{Summary of Results}
Table~\ref{tab:resultsum} collects what each experiment established, together with the scope within which the conclusion holds.

\begin{table}[H]
\centering
\caption{Summary of experimental findings and their scope.}\label{tab:resultsum}
\small
\begin{tabular}{@{}p{3.1cm}p{6.4cm}p{5.4cm}@{}}
\toprule
Experiment & Finding & Scope\\
\midrule
Tamper rate & 100\% accuracy, 0 FP, 0 FN at every rate (0--50\%); detections equal injected tampering & synchronous commitment; coordinate-only tampering; 2,500 objects\\
Commit policy (BIL-D) & FP $=0$ throughout; FN rises with both thresholds, from 0 at $B=1$ to roughly one third at $B=20$, $\Delta=10$\,s; effects compound & conditional on tampering during lag; update and query rates matter\\
Per-operation overhead & per-record cost roughly 0.5--0.8\,\textmu s (prototype estimate); relative overhead +9.2\% (insert), +28\% (local update), +2.3\% (range query) & prototype baseline; workload mix determines the relevant figure\\
Latency decomposition & BIL is 2.3\% of 31.6\,ms; deduplication (15.8\%) and unattributed time (75.4\%) dominate & 75\% unattributed; slow baseline\\
Scalability & near-constant growth: $\times1.2$ per decade for insert/update, $\times1.07$ for range query & projection, not a measurement\\
Query radius & objects and latency grow super-linearly; accuracy/recall/FPR stay 100/100/0 & single dataset; fixed tamper rate\\
Attack matrix & BIL-D detects $0\%$ of timestamp-raise, forged-copy and in-lag attacks; BIL-P detects $100\%$ with $0$ false positives in $285{,}000$ honest objects; HMAC closes rewrite, audit closes rollback and deletion; sub-resolution changes detected with probability about $10\%$ & 12 actions; $N=2{,}500$ (30 seeds) and $100{,}000$ (3 seeds); one adversary model per row\\
Policy, BIL-D vs BIL-P & BIL-D: FNR $0.002$--$0.04\%$ (random) and $66$--$95\%$ ($\approx1-1/B$, adaptive); BIL-P: $0$ in all 40 configurations & virtual clock; $\Delta$ had no effect at the simulated rate; ledger-write metric uninformative\\
Cost vs.\ Merkle & Merkle single-leaf update $2.2$--$7.1\times$ BIL commit; proof and verify $2.8$--$7.6\times$ BIL verify; Merkle grows $\approx1.26\,\mu$s per level, BIL shows no growth trend; BIL commit $2.4$--$7.3\,\mu$s & $N\le10^6$; cells noisy across $N$; cost only; weaker guarantee than ADS\\
Optimised baseline & per-record verification $1.35$--$1.62\,\mu$s; verification takes $30$--$44\times$ (naive) and $59$--$65\times$ (optimised) the plain query & flat grid without spatial filtering; uniform and skewed\\
Concurrency & sharded BIL $0.62\to1.74$ M commits/s (1 to 8 threads); global-lock Merkle $0.09\to0.06$ M/s & commitment layer only; single run; one machine\\
\bottomrule
\end{tabular}
\end{table}

Taken together, the results support five conclusions. First, the lag false negatives are a property of the verification rule, not of batching: BIL-P removes them entirely, and against an adversary that times its attacks to the queue BIL-D fails in $1-1/B$ of cases. The experiments that return ideal values do so because the corresponding propositions guarantee them, and the experiment that returns a non-ideal value (commit lag) does so exactly where the analysis identifies an exposure. Second, the timestamp-based exposure is real and measurable: BIL-D detects $0$ of $15{,}000$ attacks that raise a timestamp or add a forged higher-timestamp copy, and the prototype's own rule, which tests the opposite direction, fails on lowered timestamps and raises false alarms on every object whose commitment is queued. Third, each hardening step closes exactly one further exposure (HMAC for rewriting, the anchored chain for rollback, the ledger-to-index audit for deletion), and none is redundant. Fourth, per-record commitment is cheaper than a Merkle update by a factor of $2$--$7$ at $N\le10^6$ and scales across writer threads where a single-root Merkle tree does not. Fifth, the relative overhead of verification is not generally small: it is $2.3\%$ of the slow prototype's range query but $30$--$65$ times the query time of a fast flat-grid index, so the absolute per-record cost of $1.4$--$1.6\,\mu$s, not the percentage, is the figure that transfers, and verifying an entire result set at every query is expensive for a fast index. A coarse, single-number overhead estimate can thus be directionally correct about the magnitude of BIL-specific cost on one system while being misleading on another, and the stage-level decomposition together with the absolute per-record cost should guide where future optimization effort is spent. The results characterize the evaluated designs under specific adversaries and workloads, and should be read together with the limitations in Section~\ref{sec:lim}.

%=====================================================================
\section{Limitations}\label{sec:lim}
\textbf{Scope of the security guarantees.} BIL-P's guarantees hold only if the pending queue, the key and the anchor are outside the adversary's reach; an adversary controlling the whole process defeats every variant. Changes below the encoding resolution are detected only with probability about $\delta\,10^{d}$. BIL-P gives integrity of returned or previously committed records, not completeness of arbitrary query results; a per-bucket digest would be needed for the latter. The attack matrix models an index-side and ledger-side adversary on one machine and treats each row as one adversary model.

\textbf{Evaluation of BIL-P outside the integrated index.} The BIL-P verifier was evaluated in an index-agnostic record model that reproduces LHashMov's bucket-fetch interface, and not inside the integrated LHashMov prototype. Likewise, the concurrency experiment measures the commitment layer only; a concurrent LHashMov with bucket-level synchronisation, a pending queue and a chain are untested, and clock skew across machines, which could interact with the wall-clock grace window of BIL-D, is not exercised.

\textbf{Dependence of relative overhead on the baseline.} The 2.3\% figure and the per-operation percentages describe the prototype, whose range query is slow and whose latency has a large unattributed component. Against an optimised flat grid, verification takes $59$--$65$ times as long as the query. The flat-grid baseline performs no per-object spatial filtering, so its ratio is an upper bound for a real index.

\textbf{Absolute per-record costs.} The per-record costs depend on the hash implementation and on the canonical encoding, neither of which was optimised, and some cells of the cost table vary non-monotonically across $N$ beyond their intervals. The concurrency experiment is a single run without intervals.

\textbf{Commit-policy experiments.} The false-negative rates of BIL-D depend on how the tampering is timed relative to writes, and the throughput benefit of batching is argued rather than measured.

\textbf{Statistical reporting.} The detection, policy-prototype, per-operation, decomposition, scalability and radius experiments report averaged results without run-to-run dispersion, and the detection experiment uses 2,500 objects. Because a cryptographic hash comparison is deterministic, a 100\% accuracy result is expected by construction under that tamper model; its value is in confirming that the implementation realizes the property, not in providing statistical evidence about adversaries.

\textbf{Projected, not measured, large-scale behavior.} The scalability results beyond the directly measured range are an extrapolation under a selectivity-preserving assumption. Real deployments at very large object counts may exhibit effects, such as memory pressure, cache behavior at larger working sets, and ledger growth itself becoming a bottleneck, that a projection cannot anticipate. Ledger and memory growth were not measured.

\textbf{Dataset generality.} The prototype results come from a single dataset generated over one road network. Results on further Brinkhoff networks and on real trajectories are not provided; the optimised-baseline experiment adds a second, skewed synthetic distribution, but different mobility patterns, densities and update-to-query ratios could shift the relative cost of deduplication, bucket pruning and split frequency.

%=====================================================================
\section{Conclusion}\label{sec:conc}
This paper presented the Blockchain Integrity Layer, a decoupled commitment scheme that adds tamper detection to the LHashMov spatiotemporal index without modifying its internal structures. A SHA-256 design with lag-tolerant verification (BIL-D) achieves 100\% accuracy with no false positives and no false negatives under synchronous commitment across tamper rates from 0\% to 50\%, a result explained by the deterministic, avalanche-driven behavior of the hash comparison rather than by any property of the tamper rate. Under a hybrid commit policy, however, BIL-D loses detection as the ledger is allowed to lag, and the loss compounds across the batch and time thresholds.

The analysis and the attack matrix show that the commit-lag false negatives and a timestamp-forgery evasion share one cause: the use of an attacker-controllable timestamp to decide whether the ledger is stale. BIL-P removes that dependence by consulting trusted pending state, which makes the verdict exact for any commit policy: in the attack matrix it detects every timestamp, forgery and in-lag attack with no false positive in $285{,}000$ honest objects, where BIL-D detects none, and against an adaptive adversary it misses nothing where BIL-D misses $1-1/B$ of attacks. A keyed, chained and anchored ledger with an audit pass additionally closes ledger rewriting, rollback and deletion under stated assumptions, each step closing one exposure. Per-record commitment costs $2$--$7$ times less than a Merkle update at $N\le10^6$, shows no growth with $N$ in the range tested where the Merkle cost grows by about $1.3\,\mu$s per tree level, and scales across writer threads where a single-root Merkle tree does not (a $29\times$ throughput gap at eight threads).

The cost profile must be read with care. The BIL-specific share of range-query time is $2.3\%$ on the slow prototype, where deduplication and unattributed effects dominate, but against a flat-grid index with an optimised pipeline verifying every returned record takes $59$--$65$ times as long as the query itself, at a stable cost of about $1.4$--$1.6\,\mu$s per record. BIL is therefore an inexpensive per-record mechanism with an exact, exploitation-resistant verdict, whose cost per query is proportional to the result-set size and is large relative to a fast index. The contribution is the exact treatment of lag and deduplication together with this measured cost profile, not the commitment primitive and not a claim of negligible overhead, and the guarantees hold within the threat model of Section~\ref{sec:threat}.

%=====================================================================
\section{Future Work}\label{sec:future}
\textbf{Lowering the per-record verification cost.} Since verification dominates query time on a fast index, a binary canonical encoding in place of formatted decimals, hardware-accelerated SHA-256, and per-object verdict caching invalidated on update should be measured together with their effect on the guarantee.

\textbf{Commit-policy evaluation.} The policy sweep should be repeated with $\Delta\in\{10,25,50,100,200\}$\,ms or lower event rates so that the time trigger binds, and with flush operations counted against a durable ledger, so that the amortisation benefit of batching is measured. An adaptive commit policy that tightens or relaxes the window with load is now motivated by durability and write amplification rather than detection, since BIL-P makes detection independent of the policy.

\textbf{Integrated evaluation.} BIL-P should be run inside LHashMov, and finer-grained instrumentation of the range-query path would allow the unattributed latency residual to be attributed.

\textbf{Multi-writer and distributed deployment.} A concurrent LHashMov with bucket-level synchronisation, a partitioned Merkle baseline, and a replicated deployment would require revisiting the freshness invariant under real clock skew rather than a single-machine wall-clock grace window. Repeated runs of the cost and concurrency experiments would bound between-run variation.

\textbf{Broader adversaries and completeness.} Adversaries that control the pending queue, the key or the anchor, and perturbation magnitudes varied relative to the encoding resolution, are natural extensions. A per-bucket digest could give completeness of results, at a cost that should be measured against the Merkle baseline.

\textbf{Additional datasets and large-scale validation.} Repeating the full suite on further Brinkhoff networks, on real trajectories, and with different density and update-to-query ratios would test the generality of the findings, and directly measuring insertion, update and range-query behavior at the large end of the scalability sweep would confirm or revise the projection.

%=====================================================================
\section*{Funding}
This research did not receive any specific grant from funding agencies in the public, commercial, or not-for-profit sectors.

%=====================================================================


\begin{thebibliography}{99}\small
\bibitem{r1} N. Chaudhry and M. M. Yousaf, ``A hash-based index for processing frequent updates and continuous location-based range queries,'' \emph{Knowledge and Information Systems}, pp. 1--39, 2023.
\bibitem{r2} N. Chaudhry and M. M. Yousaf, ``Concurrency control for real-time and mobile transactions: Historical view, challenges, and evolution of practices,'' \emph{Concurrency and Computation: Practice and Experience}, vol. 34, no. 3, e6549, 2022.
\bibitem{r3} W. Litwin, ``Linear hashing: A new tool for file and table addressing,'' in \emph{Proc. 6th VLDB}, 1980, pp. 212--223.
\bibitem{r4} A. Guttman, ``R-trees: A dynamic index structure for spatial searching,'' \emph{ACM SIGMOD Record}, vol. 14, no. 2, pp. 47--57, 1984.
\bibitem{r5} N. Beckmann, H.-P. Kriegel, R. Schneider, and B. Seeger, ``The R*-tree: An efficient and robust access method for points and rectangles,'' \emph{ACM SIGMOD Record}, vol. 19, no. 2, pp. 322--331, 1990.
\bibitem{r6} S. Saltenis, C. S. Jensen, S. T. Leutenegger, and M. A. Lopez, ``Indexing the positions of continuously moving objects,'' \emph{ACM SIGMOD Record}, vol. 29, no. 2, pp. 331--342, 2000.
\bibitem{r7} J. Nievergelt, H. Hinterberger, and K. C. Sevcik, ``The grid file: An adaptable, symmetric multikey file structure,'' \emph{ACM Trans. Database Syst.}, vol. 9, no. 1, pp. 38--71, 1984.
\bibitem{r8} S. Papadopoulos, Y. Yang, and D. Papadias, ``CADS: Continuous authentication of data streams,'' in \emph{Proc. 33rd VLDB}, 2007, pp. 135--146.
\bibitem{r9} F. Li, M. Hadjieleftheriou, G. Kollios, and L. Reyzin, ``Dynamic authenticated index structures for outsourced databases,'' in \emph{Proc. ACM SIGMOD}, 2006, pp. 121--132.
\bibitem{r10} R. C. Merkle, ``A certified digital signature,'' in \emph{CRYPTO 1989}, LNCS 435, 1989, pp. 218--238.
\bibitem{r11} S. Nakamoto, ``Bitcoin: A peer-to-peer electronic cash system,'' 2008. [Online]. Available: \url{https://bitcoin.org/bitcoin.pdf}
\bibitem{r12} E. Androulaki et al., ``Hyperledger Fabric: A distributed operating system for permissioned blockchains,'' in \emph{Proc. EuroSys}, 2018, pp. 30:1--30:15.
\bibitem{r13} NIST FIPS PUB 180-4, \emph{Secure Hash Standard (SHS)}, 2015.
\bibitem{r14} D. Pfoser, C. S. Jensen, and Y. Theodoridis, ``Novel approaches in query processing for moving object trajectories,'' in \emph{Proc. VLDB}, 2000, pp. 395--406.
\bibitem{r15} A. P. Sistla, O. Wolfson, S. Chamberlain, and S. Dao, ``Modeling and querying moving objects,'' in \emph{Proc. ICDE}, 1997, pp. 422--432.
\bibitem{r16} X. Xu et al., ``The blockchain as a software connector,'' in \emph{Proc. WICSA}, 2016, pp. 182--191.
\bibitem{r17} Y. Tao and D. Papadias, ``MV3R-tree: A spatio-temporal access method for timestamp and interval queries,'' in \emph{Proc. VLDB}, 2001, pp. 431--440.
\bibitem{r18} L. Ioannou et al., ``Privacy-aware query processing over GPS traces,'' in \emph{Proc. MDM}, 2010, pp. 1--6.
\bibitem{r19} T. Brinkhoff, ``A framework for generating network-based moving objects,'' \emph{GeoInformatica}, vol. 6, no. 2, pp. 153--180, 2002.
\bibitem{r20} C. Xu, C. Zhang, and J. Xu, ``vChain: Enabling verifiable Boolean range queries over blockchain databases,'' in \emph{Proc. ACM SIGMOD}, 2019, pp. 141--158.
\bibitem{r21} C. Zhang, C. Xu, J. Xu, Y. Tang, and B. Choi, ``GEM$^2$-tree: A gas-efficient structure for authenticated range queries in blockchain,'' in \emph{Proc. IEEE ICDE}, 2019, pp. 842--853.
\bibitem{r22} Z. Ge, D. Loghin, B. C. Ooi, P. Ruan, and T. Wang, ``Hybrid blockchain database systems: Design and performance,'' \emph{Proc. VLDB Endowment}, vol. 15, no. 5, pp. 1092--1104, 2022.
\bibitem{r23} J. Lee, T. Kwon, M. Seo, and S. Jung, ``Hierarchical quadrant spatial LSM tree for indexing blockchain-based geospatial point data,'' \emph{IEEE Access}, vol. 11, pp. 118088--118104, 2023.
\bibitem{r24} D. Xu, N. Ren, and C. Zhu, ``Integrity authentication based on blockchain and perceptual hash for remote-sensing imagery,'' \emph{Remote Sensing}, vol. 15, no. 19, 4860, 2023.
\bibitem{r25} Y. Ren, D. Huang, W. Wang, and X. Yu, ``BSMD: A blockchain-based secure storage mechanism for big spatio-temporal data,'' \emph{Future Generation Computer Systems}, vol. 138, pp. 328--338, 2023.
\bibitem{r26} M. Han, X. Yang, H. Su, Y. Zhao, D. Huang, and Y. Ren, ``Spatio-temporal big data collaborative storage mechanism based on incremental aggregation subvector commitment in on-chain and off-chain systems,'' \emph{ISPRS Int. J. Geo-Information}, vol. 13, no. 8, 280, 2024.
\bibitem{r27} B. Zhou, J. Zhao, G. Chen, and Y. Yin, ``Security authentication mechanism of spatio-temporal big data based on blockchain,'' \emph{Applied Sciences}, vol. 13, no. 11, 6641, 2023.
\bibitem{r28} M. A. Yağız, F. Horasan, and A. H. Yurttakal, ``Lightweight tamper-evident log integrity verification for IoT edge environments: A Merkle tree pipeline with adaptive chunking,'' arXiv:2605.00065, 2026.
\bibitem{r29} Y. She and B. Yin, ``Enabling authenticated query services on multi-dimensional data in collaborative blockchain,'' in \emph{CollaborateCom 2024}, LNICST vol. 625, Springer, Cham, 2026, doi:10.1007/978-3-031-93254-0\_1.
\bibitem{r30} B. Yin and T. Xie, ``Supporting efficient and verifiable keyword queries on dynamic blockchain data,'' \emph{J. Systems Architecture}, vol. 175, 103781, 2026, doi:10.1016/j.sysarc.2026.103781.
\bibitem{r31} F. Arboleda, L. Quintero, and G. Garani, ``Trajectory-based behavioral analytics for blockchain systems,'' \emph{Algorithms}, vol. 19, no. 5, 356, 2026, doi:10.3390/a19050356.
\bibitem{r32} H. Krawczyk, M. Bellare, and R. Canetti, ``HMAC: Keyed-hashing for message authentication,'' RFC 2104, IETF, 1997.
\bibitem{r33} S. A. Crosby and D. S. Wallach, ``Efficient data structures for tamper-evident logging,'' in \emph{Proc. 18th USENIX Security Symposium}, 2009, pp. 317--334.
\bibitem{r34} E. B. Wilson, ``Probable inference, the law of succession, and statistical inference,'' \emph{J. American Statistical Association}, vol. 22, no. 158, pp. 209--212, 1927.
\end{thebibliography}
\end{document}